\documentclass[conference]{IEEEtran}
\pdftrailerid{}
\usepackage{algorithmic}
\usepackage{bmpsize}
\usepackage{hyperref}
\hypersetup{
  bookmarks=true,
  colorlinks=true,%
  citecolor=black,%
  filecolor=black,%
  linkcolor=black,%
  urlcolor=black,%
  pagebackref=true,%
  breaklinks=true,%
  pdfcreator={},%
  pdfproducer={}
}
\usepackage{boldline}
\usepackage{booktabs}
\usepackage{graphicx}
\usepackage{makecell}
\usepackage{mathtools}
\usepackage{multirow}
\usepackage{pifont}
\usepackage{arydshln}
\usepackage{xspace}
\usepackage{xurl}
\usepackage{url}
\usepackage{microtype}
\usepackage{textcomp}
\usepackage{xparse}
\usepackage{amsmath}
\usepackage{bigdelim}
\usepackage{listings}
\usepackage{color}
\usepackage{xcolor}
\usepackage{tikz}
\usepackage{colortbl}
\usepackage{array}
\usepackage{subcaption}

\newcommand{\toolname}{LeakChain\xspace}

\definecolor{backcolour}{RGB}{242,242,242}
\definecolor{softgreen}{RGB}{34, 139, 87}
\definecolor{gray}{rgb}{0.5,0.5,0.5}
\definecolor{blue(ncs)}{rgb}{0.0, 0.53, 0.74}
\definecolor{dkgreen}{rgb}{0,0.5,0}

\lstdefinelanguage{yaml}{
  keywords=[1]{functions,events,event},
  keywordstyle=[1]\color{softgreen},
  basicstyle=\ttfamily\footnotesize,
  sensitive=false,
  commentstyle=\color{gray}\itshape,
  stringstyle=\color{orange},
  morecomment=[l]{\#},
  moredelim=[s][\color{blue(ncs)}]{onUpload}{:},
  moredelim=[s][\color{blue(ncs)}]{example-bucket}{\ },
}

\lstdefinestyle{yamlstyle}{
  frame=tb,
  language=yaml,
  aboveskip=3mm,
  belowskip=3mm,
  showstringspaces=false,
  columns=flexible,
  basicstyle={\small\ttfamily},
  numbers=left,
  numberstyle=\tiny\color{gray},
  numbersep=5pt,
  keywordstyle=\color{dkgreen},
  breaklines=true,
  breakatwhitespace=true,
  backgroundcolor=\color{backcolour},
  tabsize=2,
}

\begin{document}

\newcommand{\ptitle}{\toolname{}:
Detecting Sensitive Data Leakage Across Distributed Serverless Applications}
\title{\ptitle}

\author{\IEEEauthorblockN{Maryam Rostamipoor}
\IEEEauthorblockA{Stony Brook University\\
mrostamipoor@cs.stonybrook.edu}
\and
\IEEEauthorblockN{Aliakbar Sadeghi}
\IEEEauthorblockA{Stony Brook University\\
alisadeghi@cs.stonybrook.edu}
\and
\IEEEauthorblockN{Michalis Polychronakis}
\IEEEauthorblockA{Stony Brook University\\
mikepo@cs.stonybrook.edu}}

\maketitle
\begin{abstract}

Serverless applications
routinely handle sensitive data such as API keys, access
tokens, and database credentials, which flow across functions
via queues, storage buckets, databases, and other services.
Existing static analysis tools are not designed to track sensitive data across
these service boundaries, nor do they account for potential misconfigurations of the
cloud resources through which data flows.

We present \toolname{}, a static analysis framework that detects sensitive data
leakage in serverless applications by combining taint tracking with
Infrastructure-as-Code (IaC)-derived execution semantics and resource security
configurations. \toolname{} extracts function trigger relationships and
misconfiguration annotations from IaC templates, and uses them to augment a
unified taint analysis that tracks sensitive data across intra-function,
inter-function, and service-mediated paths.
We implemented \toolname{} on top of CodeQL for Python-based AWS Lambda applications deployed with the Serverless Framework and AWS SAM,
and evaluate it on \emph{LeakBench}, a purpose-built benchmark comprising 36
serverless applications,
as well as 1,698 real-world multi-function, multi-service applications
from GitHub.
\toolname{}
achieves 100\% precision and 92.4\% recall on LeakBench,
and detects 1,170 sensitive data exposure flows in the real-world study,
880 of which are manually confirmed (75.2\% precision).
Nearly half of the detected flows (44.2\%) cross function or service
boundaries---exposures that are invisible to conventional code-only analysis, while
83\% of the applications that deliver sensitive data to a cloud service send it
to at least one resource their own IaC leaves insecurely configured.
\end{abstract}


\section{Introduction}
\label{sec:intro}

Unlike conventional long-running applications, serverless applications are
distributed collections of stateless functions that interact through cloud
services and configuration-driven triggers, relying on external services
(e.g., storage buckets, databases) to store state and access protected
resources~\cite{rostamipoor2025LeakLess,growlithe,raffa2025cloudflow}.
Serverless computing frameworks are also increasingly used to implement
security-critical functionality, such as authentication, authorization, and
fine-grained access
control~\cite{datta2020WorkflowIAM,hamza2025SecurityServerless, akkodis-serverless-identity},
introducing sensitive user-provided inputs into function execution. As a result, serverless
applications routinely handle \emph{sensitive data}, including API keys, access
tokens, database credentials, and cryptographic keys, often passed via
environment variables, configuration files, or function handler
arguments~\cite{marin2022serverless,permiso2024serverless}. Leakage of such
sensitive data can enable unauthorized
access, privilege escalation, and long-term compromise of dependent services.

Despite available access controls, encryption, and managed secrets
services, preventing sensitive data leakage remains challenging due to
configuration complexity and configuration-driven execution
semantics~\cite{owasp-serverless-top10,groundhog,rostamipoor2025LeakLess, elyadmani2025filekeysremoved, growlithe,raffa2025cloudflow}.
The OWASP Serverless Top~10 identifies \emph{Security Misconfiguration} and
\emph{Sensitive Data Disclosure} as key risks, including logging sensitive
values and unintentionally storing secrets in managed
services~\cite{owasp-serverless-top10}.
The resulting exposures are neither isolated nor historical: the Accenture
leak left storage buckets publicly downloadable, exposing tens of thousands of
plaintext passwords and the master key to the firm's cloud key-management
service~\cite{upguard_accenture2017}; a 2024 extortion campaign harvested cloud
credentials from exposed environment-variable files across more than
100{,}000 domains~\cite{unit42_envleak2024}; and large-scale studies continue
to recover valid credentials from misconfigured cloud
storage~\cite{elyadmani2025filekeysremoved, cloud-storage-buckets, role-of-misconfigurations, tenable-cloud-report, isaca-serverless-risks}.

While intra-function sensitive data flow is well-handled by conventional
data flow analysis,
serverless applications introduce propagation mechanisms invisible to
code-level call graphs~\cite{raffa2025cloudflow,growlithe}.
Sensitive data may
flow across function boundaries due to configuration-driven event triggers and
remote invocations, forming inter-serverless-function data flows. Independently,
sensitive data may also propagate via cloud-managed services, such as object
storage, message queues, databases, and external endpoints. These
service-mediated flows can occur both within a single function execution and
across multiple functions, depending on how services are accessed and reused.
Platform optimizations such as warm container reuse introduce implicit
cross-invocation flows, further obscuring sensitive data
provenance~\cite{groundhog,Song2024REWIND}. Together, these
characteristics complicate static reasoning about sensitive data propagation,
rendering analysis techniques designed for monolithic or long-running
applications insufficient for serverless systems~\cite{raffa2025cloudflow}.

Recent serverless-specific analysis techniques recover execution semantics by rewriting the
program representation to incorporate configuration-derived
behavior~\cite{raffa2025cloudflow}, or by constructing an application-level
dataflow graph that captures interactions inferred from infrastructure
definitions~\cite{growlithe}.
While effective for vulnerability
detection and policy compliance checking, these approaches are not designed to
answer the exposure-centric question central to sensitive data leakage:
\emph{under what conditions does sensitive data propagate to insecure or
externally accessible cloud resources in serverless applications?} In
particular, existing analyses do not incorporate the security posture of cloud
resources, preventing them from distinguishing benign persistence of sensitive
data from actual exposure caused by misconfigured infrastructure.
Propagation through cloud-managed resources is often treated as
runtime-determined and therefore outside static
analysis~\cite{wang2026symflow}. We show it need not be: once a producer's
write and a consumer's read resolve to the same IaC-declared resource, their
link follows from the deployment rather than from any particular execution,
yielding 284 confirmed leaks of this shape across 31 applications.

These observations motivate a static analysis that reasons about
\emph{implicit data flows across serverless boundaries} together with the
\emph{infrastructure security configuration} of their destinations. We present
\emph{\toolname{}}, which takes the application source code and its IaC
templates as input. An \emph{IaC analyzer} extracts function triggers, resource
bindings, and security-relevant misconfigurations from the templates; a unified
static data-flow analysis then tracks sensitive data from pre-modeled sources
across \emph{intra-function}, \emph{inter-function}, and
\emph{service-mediated} paths, using pre-modeled propagation hops instantiated
by those IaC facts. A violation is reported when the data reaches a sink that
inherently exposes it, or a managed resource its own IaC leaves insecure or
externally accessible.

We implemented \toolname{} on top of CodeQL~\cite{codeql-github} for Python-based
AWS Lambda applications deployed with the Serverless
Framework~\cite{serverless-platform} and AWS SAM.
We evaluate \toolname{} on \emph{LeakBench}, a purpose-built benchmark of
36 serverless applications, and on 1,698 real-world
GitHub repositories. On LeakBench, \toolname{} achieves 100\% precision,
92.4\% recall, and an F1-score of 96.0\%. In the real-world study,
it detects 1,170 flows across 191 of the 1,175
repositories that handle sensitive data, 880 of which are
manually confirmed (75.2\% precision). Three quarters of the confirmed leaks (76.8\%)
depend on infrastructure code, either traversing a configuration-defined hop or
reaching a service whose exposure only its IaC declares. Among
applications that deliver sensitive data to a cloud service, 83\% send it to at
least one resource their own IaC leaves insecurely configured.

In summary, we make the following main contributions:

\begin{itemize}

  \item We present \toolname{}, a static analysis framework that detects
  sensitive data leakage in serverless applications by joining data-flow
  reachability with the deployed security configuration of each destination.

  \item We design an IaC-guided augmentation mechanism that makes
  configuration-defined execution semantics and resource security posture
  explicit to the analysis.

  \item We implement \toolname{} as a CodeQL taint-tracking configuration extended with
  trigger and service-mediated propagation hops that capture data flows absent
  from code-level call graphs.

  \item We construct \emph{LeakBench}, a benchmark of 36 serverless
  applications covering multi-hop and service-mediated propagation chains,
  sanitization barriers, and known modeling limitations.

  \item We conduct a large-scale study of 1,698 real-world serverless
  applications, characterizing sensitive data handling practices and
  exposure-relevant misconfigurations.

\end{itemize}

\section{Background}
\label{sec:background}

\subsection{Serverless Event-Driven Architecture}
\label{sec:serverless-background}
Serverless event-driven architecture is a cloud computing paradigm in which
applications are composed of lightweight functions executed automatically in
response to events, without requiring developers to manage servers or runtime
infrastructure~\cite{event-driven}. In this model, cloud providers provision,
scale, and maintain the underlying execution environment, allowing developers
to focus on application logic.

A core component of serverless architectures is the Function-as-a-Service
(FaaS) model~\cite{serverless-problems,aws}. Developers implement applications
as collections of short-lived stateless functions, each performing a specific
task. These functions are invoked by a wide range of events, including HTTP
requests, object storage updates, database modifications, or messages
published to queues and topics~\cite{raffa2025cloudflow}.

Function invocations are determined by deployment-time configuration~\cite{event-driven}.
When an event occurs (e.g., a file upload or a queue message), the platform
automatically invokes the corresponding function and manages
scaling and execution~\cite{iac}.
The triggered function may in turn interact with other services,
generating additional events that activate downstream functions.

\subsection{Infrastructure-as-Code (IaC)}
\label{sec:iac-background}
Rather than relying on manual setup,
serverless applications
use Infrastructure-as-Code (IaC) templates to declaratively specify their
cloud resources and relationships~\cite{iac}, enabling automated provisioning
and management. Common IaC frameworks such as AWS
CloudFormation~\cite{cloudFormation}, AWS Serverless Application Model
(SAM)~\cite{sam}, and the Serverless Framework~\cite{serverless-platform} allow
developers to define application infrastructure in YAML or JSON configuration
files. These templates describe resources such as functions, storage services,
databases, message queues, and access control policies.

Beyond resource specification, IaC templates define how serverless functions
are triggered and connected to
events~\cite{raffa2025cloudflow,serverless-survey}, including event-function
mappings, optional filters, and environment-specific
parameters~\cite{aws,serverless-platform}. In this context, a \emph{handler}
is the code-level entry point of a deployed serverless function, typically
specified in the IaC template as a \texttt{module.function} reference. A
\emph{trigger} denotes the event source and conditions that invoke a handler,
e.g., an object creation event in an S3 bucket, a message arrival in
an Amazon SQS queue, a notification published to an Amazon SNS topic, or an
HTTP request routed through Amazon API Gateway.

For example, Listing~\ref{lst:outbound} defines the function \texttt{onUpload},
triggered when an object is created in the \texttt{example-bucket} S3 bucket.
As a result, large parts of an application's control and data flows
are defined outside the application code and are visible only in its
deployment-time configuration~\cite{growlithe,raffa2025cloudflow}.

\begin{lstlisting}[
  frame=tb,
  caption={Simplified Serverless Framework configuration defining a function and its event trigger.},
  label={lst:outbound},
  language=yaml
]
service: example-service
provider:
  name: aws
  runtime: python3.10
functions:
  onUpload:
    handler: handler.on_upload
    events:
      - s3:
          bucket: example-bucket 
          event: s3:ObjectCreated:*
\end{lstlisting}

IaC templates also specify security-relevant properties, such as identity and
access management (IAM) policies, resource permissions, and encryption
settings. Misconfigurations in these definitions can expose cloud resources to
unintended access or cause sensitive data to be stored or transmitted
insecurely~\cite{iac-weaknesses,marin2025hidden}. Since these properties are
defined at deployment time rather than within the
code, analyzing
IaC templates is essential for reasoning about the security of serverless
applications.

\section{Threat Model}
\label{sec:threatmodel}
\toolname{} focuses on detecting confidentiality violations involving sensitive
data in serverless applications composed of multiple functions deployed via
Infrastructure-as-Code (IaC) and executed in a managed cloud environment.
We treat the cloud provider’s runtime, virtualization layer, IAM enforcement,
and managed services as trusted: the cloud provider correctly enforces its
documented isolation, integrity, and availability guarantees, while application
code, configuration artifacts, and IaC templates may contain vulnerabilities or
misconfigurations that affect data confidentiality~\cite{csa2022serverless}.

Sensitive data follows the categorization suggested in LeakLess~\cite{rostamipoor2025LeakLess}
and includes secrets (e.g., API keys, credentials, access tokens,
cryptographic keys), as well as security-sensitive configuration values.
Such data may enter the application through
configuration parameters, environment variables, secret management services, or
application code, and may propagate across functions and cloud-managed
services~\cite{permiso2024serverless,sysdig2026serverless}.

We assume an external, unprivileged adversary whose objective is to exfiltrate
sensitive data that reaches cloud resources in ways that violate intended
security boundaries. The adversary can interact with the application through
public-facing interfaces (e.g., API gateways and webhooks) and observe
externally visible outputs, metadata, and resources accessible to unauthorized
principals outside the application's intended trust boundary, including data
exposed via publicly accessible logs, storage objects, messaging endpoints, or
misconfigured sinks---threats that have become increasingly prevalent in cloud
environments~\cite{csa2022serverless,varonis2024serverless,permiso2024serverless}.
The adversary lacks direct access to application source code, internal
configuration artifacts, and the cloud provider's management plane, and instead
exploits application-logic vulnerabilities or architectural misconfigurations.

Under this threat model, \toolname{} aims to conservatively identify potential
exposure paths in which sensitive data may become externally
observable due to application logic flaws or IaC-level misconfigurations.
Attacks targeting integrity, availability, privilege escalation, control-plane
compromise, or side-channel leakage independent of application-level data-flow
semantics are outside the scope of this work.

\begin{figure*}[!htbp]
  \centering
  \includegraphics[trim={0cm 0cm 0cm 0cm},width=0.999\linewidth]{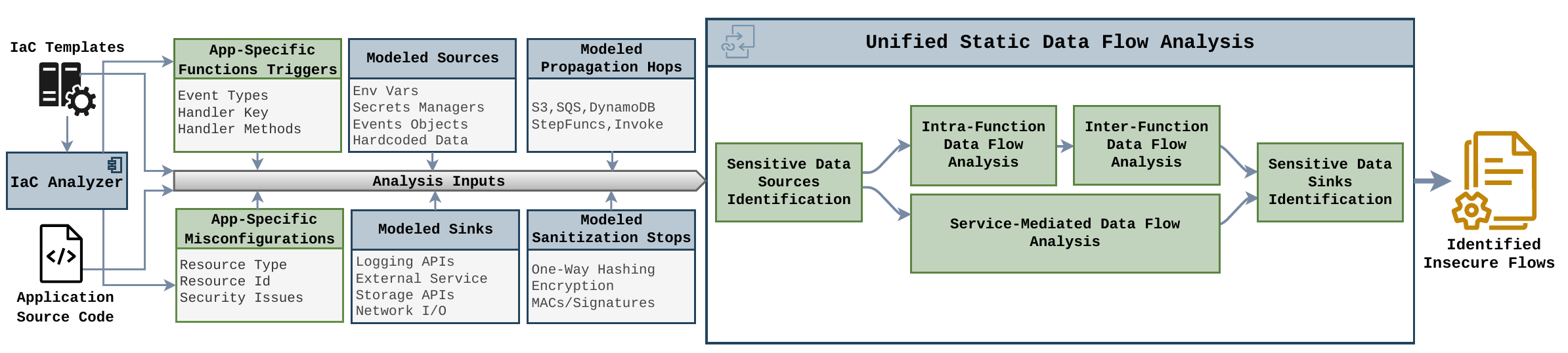}
\caption{
\toolname{} combines information from application source code
and Infrastructure-as-Code (IaC) templates to model \emph{intra-function},
\emph{inter-function}, and \emph{service-mediated} data propagation paths, and reports
violations only when sensitive data reaches security-sensitive or misconfigured sinks.
}
  \label{fig:ourapproach}
\end{figure*}

\section{Design}
\label{sec:design}

\toolname{}
uncovers sensitive data exposures in
serverless applications by jointly analyzing application code and infrastructure-as-code
(IaC) specifications. In serverless settings, execution semantics defined outside
application code cause conventional analysis approaches to miss or over-approximate
inter-function and service-mediated flows~\cite{raffa2024interservice}.
Unlike prior approaches that recover execution semantics
by rewriting application code~\cite{raffa2025cloudflow} or
reasoning over abstract application-level graphs~\cite{growlithe},
\toolname{} directly integrates IaC-derived execution semantics \emph{together
with infrastructure security configurations} into a unified static data-flow
analysis, enabling precise identification of exposure-relevant flows.

Figure~\ref{fig:ourapproach} provides an architectural overview of
\toolname{}'s design.
With the application's source code and its IaC templates as input,
an \emph{IaC analyzer} first
processes the templates to extract application-specific function triggers and
resource bindings, and identifies resources whose security
configuration may enable unintended data exposure. This information augments
the program's analysis model with configuration-defined execution semantics,
making implicit inter-function and service-mediated interactions explicit to the
analysis.

The augmented model then undergoes unified static data-flow analysis over
three further inputs: IaC-derived execution semantics, pre-modeled sensitive
sources and sinks, and pre-modeled propagation hops and sanitization
barriers.
The hop models are defined at the platform level, independently of any
application, and are instantiated by the IaC-derived facts to determine which
flows are feasible in the application at hand.
From each sensitive source, the analysis tracks propagation along
\emph{intra-function}, \emph{inter-function}, and \emph{service-mediated}
paths, reporting a violation only when the data reaches a misconfigured
resource or an inherently sensitive operation such as logging or returning data
from an API handler.

Our current \toolname{} prototype is designed for
applications deployed on AWS
Lambda~\cite{lambda}, but the underlying analysis
can be generalized to
other serverless platforms that rely on configuration-driven execution and
managed cloud services. The remainder of this section presents each component in
detail, following the structure shown in Figure~\ref{fig:ourapproach}.

\subsection{IaC-Guided Analysis Augmentation}
\label{sec:iac-guided-augmentation}

As a first step, \toolname{}'s IaC analyzer processes the IaC templates to
construct a structured representation of the application’s cloud resources,
function definitions, security configurations, and their interconnections,
capturing how functions are invoked, how resources are bound to application
logic, and what configuration parameters govern access and exposure. From this
representation, \toolname{} extracts both function triggers and
security-relevant properties.
\toolname{} integrates the extracted IaC information directly into the
analysis model by translating trigger relations and resource bindings into
additional invocation edges and resource annotations in the data-flow graph,
and attaching identified misconfigurations as security attributes of the
corresponding resources.

\subsubsection{Application-Specific Function Triggers}
\label{sec:function-triggers}

The IaC analyzer performs two key tasks to make implicit execution
flows explicit to the analysis. \emph{First}, it resolves deployed
function handlers to their corresponding code-level definitions by
mapping \texttt{module.function} strings to concrete source locations.
\emph{Second}, it extracts trigger specifications that describe how each
function is invoked by cloud services or other functions.

The result of both tasks is encoded in the following
tuple, associating an event source with its resolved handler:
$\langle
\mathit{eventType},\,
\mathit{eventKey},\,
\mathit{triggeredFuncId},\,
\mathit{triggeredMethod}
\rangle$.
The \texttt{eventType} names the trigger source (e.g., \texttt{S3},
\texttt{SQS}, \texttt{Lambda Invoke}) and the \texttt{eventKey} the resource
involved: a bucket, queue, topic, table, event bus, state machine, or function
name, given either directly or as an environment variable that resolves to it.
This is what lets the analysis link an IaC-defined trigger to code-level
references.
\texttt{triggeredFuncId} and \texttt{triggeredMethod} locate the consumer
handler, establishing a data-flow edge from the event source to the
corresponding handler.

The extracted trigger relationships are incorporated as inter-function edges.
When trigger specifications include additional filtering conditions (e.g., object key
prefix/suffix filters or event pattern constraints), \toolname{}
conservatively abstracts them and over-approximates trigger activation,
admitting additional feasible invocation paths rather than dropping the edge.

\subsubsection{Application-Specific Misconfigurations}
\label{sec:misconfigurations}

In addition to defining execution semantics, IaC templates also specify the
security posture of cloud resources and functions through access control
policies, encryption settings, and exposure-related configuration parameters.
Misconfigurations in these properties can lead to unintended data
exposure~\cite{iac-weaknesses,role-of-misconfigurations,tenable-cloud-report,marin2025hidden}.
\toolname{}’s IaC analyzer inspects these specifications to identify
application-specific misconfigurations that may render a resource or function
insecure or externally accessible.
\toolname{} extracts
application-specific misconfigurations and represents them using the tuple:
$\langle
\mathit{resourceType},\;
\mathit{resourceId},\;
\mathit{securityIssues}
\rangle$.
This tuple is the interface between the IaC analyzer and the data-flow
analysis. The \texttt{resourceType} (e.g., \texttt{S3}, \texttt{DynamoDB},
\texttt{Lambda}) selects which security checks apply, and the
\texttt{resourceId} lets the analysis correlate an IaC definition with the
code-level API usages that reference it.

The \texttt{securityIssues} field captures the misconfiguration
categories associated with a resource or function. Guided by prior
empirical studies of IaC-level data-leaking misconfigurations~\cite{iac-weaknesses,marin2022serverless},
these categories
include: (i)~overly permissive identity-based IAM policies or execution
roles granting excessive access to data stores, functions, or cloud
services; (ii)~publicly exposed or cross-account-accessible resources and
API endpoints lacking authentication controls; (iii)~missing or weak
encryption for data at rest or in transit; and (iv)~overly permissive
resource-based policies allowing broad access without sufficient principal
or condition restrictions.

\subsection{Sensitive Data Sources and Sinks}
\label{sec:sensitive-sources-and-sinks}

To detect sensitive data exposures, \toolname{} must identify where
sensitive data enters the application (sources) and where it may be exposed
(sinks). Rather than relying on generic taint tracking that treats all inputs as
potentially sensitive, \toolname{} uses pre-modeled sources and sinks that
capture the APIs and program constructs most commonly involved in sensitive
data handling in serverless applications, enabling precise tracking of when
sensitive data is introduced and when it may be exposed.

To identify relevant sources and sinks, \toolname{} relies on a curated,
platform-specific set of source and sink models that reflect the stable
semantics of managed cloud services used by serverless
applications~\cite{lambda,aws-lambda-docs}.
While recent work has explored
automatically inferring taint specifications using large language
models~\cite{li2025iris}, such specifications tend to be application-specific,
non-deterministic, and difficult to reuse across analyses. In contrast,
sensitive data introduction and exposure in serverless applications are
governed by a relatively stable set of managed services and platform
abstractions, enabling a curated and reusable set of models that supports
scalable, reproducible analysis across applications.

\begin{table}[t]
\centering
\footnotesize
\caption{Pre-modeled sensitive data sources modeled by \toolname{}.}
\renewcommand{\arraystretch}{1.1}
\begin{tabular}{@{}p{0.33\columnwidth}p{0.61\columnwidth}@{}}
\toprule
\textbf{Category} & \textbf{APIs / Fields} \\
\midrule
\textbf{Environment Variables} &
\texttt{os.environ[*]}, \texttt{os.getenv(*)} \\
\textbf{Secrets Management} &
Secrets Manager \texttt{get\_secret\_value()} \\
\textbf{Parameter Store} &
SSM \texttt{get\_parameter(\ldots,\allowbreak{} WithDecryption=True)} \\
\textbf{Event Payloads} &
\texttt{event[k]}, \texttt{event[k][*][k]}, \texttt{event[k][*][k][k]} \\
\textbf{Hardcoded Secrets} &
Sensitive string literals \\
\textbf{Identity/PII} &
\texttt{event[*][userAttributes][*]}, \texttt{event[*][claims][*]}
\\
\textbf{File Credentials} &
Content read from secret-bearing files
(\texttt{.env}, \texttt{*.pem}, \texttt{credentials.json}, \ldots) \\
\bottomrule
\end{tabular}
\label{tab:sources}
\end{table}

\subsubsection{Sensitive Data Sources}
\label{sec:sensitive-sources}

\toolname{} models sensitive data sources as program constructs and API
interfaces through which secrets, credentials, or security-critical
configuration values enter the application. In serverless environments,
such data is often introduced at runtime via configuration mechanisms and
managed cloud services, rather than through explicit user input
interfaces~\cite{vargo2018secrets,rostamipoor2025LeakLess}. Since
serverless applications access cloud services through SDK calls and
standard language constructs (e.g., environment variable lookups),
identifying sensitive sources requires modeling both.
\toolname{} models seven categories of sensitive data source, summarized in
Table~\ref{tab:sources}, spanning two kinds of value: secrets and credentials,
and personally identifiable information (PII).

How \toolname{} recognizes a sensitive value depends on how that value enters
the application, applying the most precise discriminator available. Values from
dedicated secret-management interfaces are sensitive by virtue of the interface:
Secrets Manager retrievals are always secrets, and a Parameter Store read
requesting decryption (\path{WithDecryption=True}) returns a
\path{SecureString} regardless of the parameter name. Values arriving through
generic mechanisms---environment variables, event payloads, string
literals---carry no such signal, since the same construct delivers
non-sensitive configuration like endpoint URLs and timeouts. For these,
\toolname{} discriminates by the
developer-assigned identifier name, using regular-expression patterns that
capture common credential and secret naming
conventions~\cite{rostamipoor2025LeakLess,lounici2021credentialdigger}
(summarized in Table~\ref{tab:secret-patterns}), together with exclusion
patterns that filter out common non-secret values such as file paths and date
strings.

PII is recognized through two complementary structural and
name-based criteria.
The structural criterion targets authenticated identity attributes:
when a request is authenticated through the platform's managed authentication
(e.g., an API Gateway Cognito, JWT, or Lambda authorizer), the platform validates
the caller's token and places the resulting identity attributes in a dedicated
region of the event payload, separate from ordinary request
data~\cite{aws-apigw-authorizer}. \toolname{} treats any value read from that region as sensitive \emph{regardless
of the field's name}. Provenance is both more precise than a naming heuristic,
since sensitivity follows from origin rather than from a key that happens to
match, and more complete, since these fields carry generic names and stay
open-ended through arbitrary custom attributes.
The name-based criterion complements it for personal data that arrives under
conventional names in an ordinary request---outside the authenticated identity
region---using a curated set of PII-indicative field names (e.g., \path{ssn},
\path{date_of_birth}, \path{phone}) matched against event-payload keys.

Credentials read from files use a hybrid signal: a
regular-expression match on the \emph{file name} or path (e.g., \path{.env},
\path{*.pem}, \path{credentials.json}) combined with structural scoping to the
content read from that file handle. As with any heuristic based on naming or
patterns, \toolname{} may miss sensitive values that do not follow these
conventions.

\begin{table}[t]
\centering
\footnotesize
\caption{Security-sensitive sinks modeled by \toolname{}.}
\renewcommand{\arraystretch}{1.1}
\begin{tabular}{@{}p{0.35\columnwidth}p{0.62\columnwidth}@{}}
\toprule
\textbf{Category} & \textbf{APIs} \\
\midrule
\textbf{Persistent Storage} &
S3 (\texttt{put\_object}, \texttt{upload\_file}),
DynamoDB (\texttt{put\_item}, \texttt{update\_item}),
SSM (\texttt{put\_parameter}), file writes \\
\textbf{Messaging Services} &
SQS (\texttt{send\_message}), SNS (\texttt{publish}),
EventBridge (\texttt{put\_events}) \\
\textbf{Network/External Egress} &
HTTP clients (\texttt{requests.*}),
SES (\texttt{send\_email}) \\
\textbf{Function Invocation} &
Lambda \texttt{invoke()}, Step Functions \texttt{start\_execution()} \\
\textbf{Logging/Response} &
\texttt{logging.*}, \texttt{print()},
CloudWatch (\texttt{put\_log\_events}), handler returns \\
\bottomrule
\end{tabular}
\label{tab:sinks}
\end{table}

\subsubsection{Security-Sensitive Sinks}
\label{sec:security-sensitive-sinks}

Sensitive data becomes a security concern not during internal propagation,
but when it reaches program points or cloud services that can persist,
transmit, or externally expose it beyond the application’s trust boundary.
\toolname{} models such program constructs and API interfaces as
\emph{security-sensitive sinks}. In serverless deployments, exposure
occurs primarily through managed cloud services, inter-function
invocations, and logging facilities. Serverless runtimes also provide
limited writable execution storage that may persist across invocations due
to container reuse, making local file writes another potential exposure
avenue. The sink categories modeled by \toolname{} are summarized in
Table~\ref{tab:sinks}, covering persistent storage, messaging
services, network and external egress (including outbound email),
inter-function invocations, and logging and response channels.

A handler's return value counts as a sink only when the application exposes an
HTTP surface: functions often return to internal invokers (e.g., a state
machine or another function), so treating all return values as sinks would
report data that never leaves the deployment. This condition is application
specific, since a handler with no trigger of its own may still be invoked by an
HTTP-triggered caller that relays its result.

\subsection{Pre-Modeled Propagation Hops}
\label{sec:modeled-hops}

To reason about data flows that span multiple functions and cloud-managed
services beyond explicit code-level call graphs, \toolname{} relies on two
categories of \emph{pre-modeled propagation hops}: \emph{trigger hops}, which
model configuration-defined function invocations, and \emph{service-mediated
hops}, which model data propagation through persistent cloud services without
requiring explicit invocation relationships.

\subsubsection{Trigger Hops}
\label{sec:modeled-trigger-hops}

\toolname{} pre-models the trigger hops the platform supports before
instantiating them for a specific application. For each write
API call to an event-producing service, the analysis identifies the associated
\emph{event type} and resolves the \emph{event key}---the concrete resource
identifier used to match the write operation against IaC-defined trigger
specifications. Resource identifiers are extracted from literal strings,
variable references, environment variable lookups, and selected dynamically
constructed values (e.g., f-strings with stable literal segments), then matched
against IaC-derived identifier variants. Table~\ref{tab:modeled-hops}
summarizes the supported services and corresponding APIs. Consumer functions are
resolved by mapping IaC-defined handler specifications
(\path{module.function}) to function definitions in the application
code, establishing each trigger hop's consumer endpoint.

To avoid over-approximating data propagation, \toolname{} models the structure
of event payloads delivered to handlers. In serverless applications, data is
delivered to handler functions as a structured \texttt{event} argument whose
schema is service specific. Rather than treating the entire \texttt{event}
object as tainted, the analysis follows these schemas to identify the precise
fields that deliver data, as shown in
Table~\ref{tab:modeled-hops}. For example, SQS messages are accessed via
\path{event['Records'][*]['body']}, while SNS messages appear in
\path{event['Records'][*]['Sns']['Message']}. This field-sensitive modeling
reduces false positives by considering only data propagated through documented
paths as tainted.

\subsubsection{Service-Mediated Hops}
\label{sec:modeled-service-mediated-hops}

Service-mediated hops capture a common serverless pattern: one function
writes data to a storage service and another---or the same function on a later
invocation, through container reuse---retrieves it, with no intervening trigger
or control-flow connection. A value stored in DynamoDB by \path{put_item()} and
read back by \path{get_item()} must be tracked across that gap to detect
exposure.

\toolname{} models service-mediated hops by identifying write--read pairs on the
same resource. For each supported service, the analysis: (i)~identifies API
calls that write data to the service; (ii)~identifies API calls that read data
from the service; (iii)~extracts the resource identifier from both operations;
and (iv)~connects write and read operations when the resolved resource
identifiers match. Table~\ref{tab:modeled-hops} summarizes the APIs modeled
by \toolname{}. Resource identifier matching follows the same resolution
strategy as trigger hops. Service-mediated propagation is introduced only when a
precise resource correspondence can be established; flows where resource
identifiers cannot be resolved statically may be missed.

Beyond AWS-managed services, \toolname{} applies the same write--read model to
application-managed data stores, such as databases---where the
resource identifier is the table name extracted from the executed
statement---and \emph{local files}, where sensitive data written to a file is
tracked to a subsequent read or upload of the same file, with the file path
serving as the matched identifier.
To correlate the two endpoints, \toolname{} resolves resource identifiers not
only from literals and environment lookups, but also from module-level constants
and dynamically constructed (f-string) names, and applies the same extraction
symmetrically at write and read sites, so that resources referenced through
shared constants or common naming templates are matched at both ends.

\subsection{Pre-Modeled Sanitization Barriers}
\label{sec:modeled-barriers}

Data that is encrypted or hashed before reaching a sink poses no
meaningful exposure risk. \toolname{} models such operations as
\emph{sanitization barriers}
that stop taint propagation along that path.
\toolname{} currently supports common cryptographic operations,
including: (i)~one-way hashing and key derivation functions, which render the
original value unrecoverable; (ii)~symmetric and asymmetric encryption, which
protect data confidentiality; (iii)~message authentication codes (HMAC) and
digital signatures, which cryptographically bind data to a secret key; and
(iv)~cloud-based encryption services.

\begin{figure*}[!htbp]
  \centering
  \includegraphics[trim={0cm 0cm .5cm .5cm},width=0.999\linewidth]{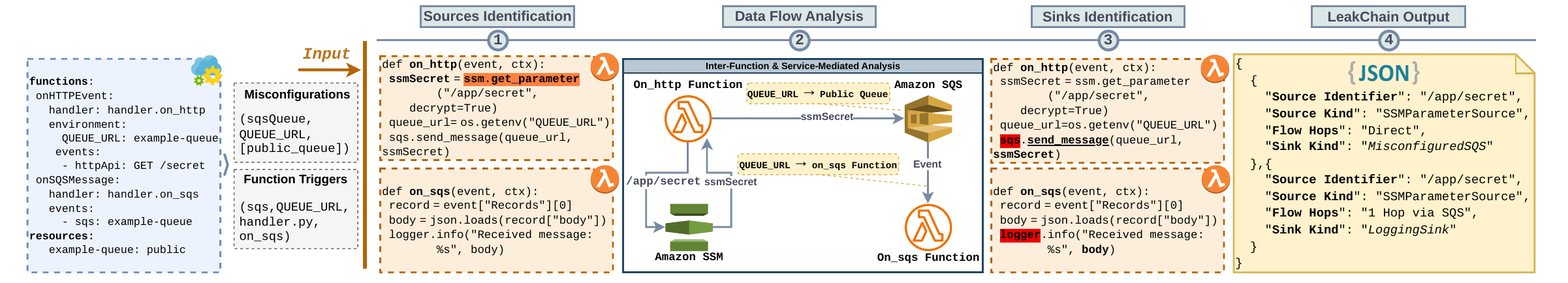}
  \caption{
  End-to-end execution of \toolname{}: an SSM secret reaches a publicly
  accessible SQS queue and, through that queue's IaC-defined trigger, a logging
  sink in a second function, yielding two reported exposures.
  }
  \label{fig:process-details}
\end{figure*}

\subsection{Unified Static Data Flow Analysis}
\label{sec:unified-static-data-flow-analysis}

\toolname{} integrates the modeled components into a unified taint analysis
that tracks sensitive data across intra-function, inter-function, and
service-mediated paths. Figure~\ref{fig:process-details} illustrates this
process on a simplified application: the IaC analyzer runs first, and its
trigger facts and misconfiguration annotations join the pre-modeled components
as input to the core analysis. From each sensitive source (Step~1), taint
propagates inter-procedurally.
When tainted data reaches a cloud service ``write'' API call, the analysis
resolves the target resource identifier and checks for correspondence with
IaC-derived trigger specifications. If matched, taint propagates
to the consumer function via a modeled trigger hop (Step~2). Similarly,
writes to persistent storage are connected to subsequent reads
via service-mediated hops,
while sanitization barriers halt taint propagation.
When tainted data reaches a security-sensitive sink (Step~3), \toolname{} reports
a potential exposure (Step~4): sinks that inherently expose data, such as logging
or handler responses, are reported unconditionally, whereas sinks backed by a
managed resource are reported only when IaC-derived misconfiguration annotations
mark that resource as insecure or externally accessible.

In the running example, \toolname{} identifies the SSM parameter read as a
sensitive source (Step~1) and propagates taint through the \path{on_http}
function: the secret is sent to SQS and, via an IaC-derived trigger hop,
into the \path{on_sqs} consumer function (Step~2). Sinks are then identified
in both functions (Step~3): the \path{sqs.send_message} call reaches a
publicly accessible queue (a misconfigured sink), and the \path{logger.info}
call in \path{on_sqs} reaches a logging sink. Both flows are reported as
potential sensitive data exposures (Step~4).

\section{Implementation}
\label{sec:implementation}

The current prototype targets Python-based
AWS Lambda applications that access managed services through the Boto3
SDK~\cite{aws} and are deployed with the Serverless
Framework~\cite{serverless-platform} or AWS SAM~\cite{sam}.
We implemented \toolname{} on top of CodeQL~\cite{codeql-github}, a declarative
program analysis framework for inter-procedural data-flow and taint-tracking
queries. Its extensible taint-tracking configuration is what allows IaC-derived facts
to enter the analysis.

The implementation consists of \emph{11.7K} lines of CodeQL (sources,
sinks, propagation hops, sanitization barriers, and the detection queries)
and \emph{3.8K} lines of Python for IaC parsing and fact generation.

\subsection{IaC Fact Generation}
\label{sec:impl-iac-facts}

CodeQL builds databases from source code but does not read IaC templates.
\toolname{} bridges this with a Python pipeline that parses Serverless
Framework manifests and AWS SAM templates and emits CodeQL library files
encoding application-specific facts as queryable predicates. A custom YAML
loader handles CloudFormation intrinsics and short-form tags (\texttt{!Ref},
\texttt{!GetAtt}, \texttt{!Sub}), and SAM templates are normalized into the
Serverless Framework representation so the extraction logic applies unchanged
to both. Serverless variable expressions are resolved conservatively to
literals where possible, and retained symbolically otherwise.
For each resource, the pipeline emits a set of identifier variants, including
the raw resource name, normalized forms (e.g., stripped of ARN prefixes),
environment variable keys whose declared value resolves to the resource, and
common suffix segments,
enabling robust matching against code-level references under
partial resolution.

Appendix~\ref{sec:appendix-iac} illustrates the pipeline on a concrete
Serverless Framework template.

\subsection{Core Taint Analysis}
\label{sec:impl-taint-tracking}

\toolname{}’s core analysis is implemented as a CodeQL taint-tracking
configuration that leverages CodeQL’s built-in inter-procedural data-flow
propagation with application-specific \emph{sources} and \emph{sinks}.
It is extended via CodeQL’s extensible predicates: \path{isAdditionalFlowStep}
introduces edges for inter-function trigger hops and service-mediated flows,
and \path{isBarrier} blocks propagation at cryptographic operations and at
non-sensitive dictionary reads.

Sensitive data \emph{sources} and security-sensitive \emph{sinks}
(Tables~\ref{tab:sources} and~\ref{tab:sinks}) are implemented as CodeQL classes.
For AWS service interactions, \toolname{} models both the \emph{client} and
\emph{resource} interfaces of the Boto3 SDK to cover the full range of service
APIs. Each category applies the recognition strategy of
Section~\ref{sec:sensitive-sources}: name-based key matching
(Table~\ref{tab:secret-patterns}) extracts identifiers from string literals,
subscript expressions, keyword arguments, and nested access patterns (e.g.,
\path{event["body"]["credentials"]}); the PII class follows the identity object
(\path{userAttributes}/\path{claims}) through intermediate variable assignments
so that indirect accesses are captured; and the file-credential class scopes
taint to the \emph{content} read from a matched file handle.

Reporting is gated on infrastructure exposure at the sink. Exfiltration sinks
that inherently expose data---logging, outbound HTTP requests, email delivery
(SES), handler responses, and local file writes, which expose no
IaC-managed resource to gate on---are reported unconditionally, whereas
managed-service write sinks (e.g., S3, DynamoDB, SQS) are reported only when the
IaC analyzer has annotated
them
as misconfigured.

Identifying the HTTP surface (Section~\ref{sec:security-sensitive-sinks}) cannot
rely on manifests alone, since API entry points are often declared in CDK or
Terraform, which our parsers do not model. When an application declares no
\path{http} trigger, \toolname{} scans the code for API-defining constructs,
e.g., \path{RestApi}, \path{HttpApi}, Lambda function URLs, and the Terraform
equivalents, recording each as a distinct \path{api-entrypoint} fact that is
kept apart from trigger events to avoid inducing spurious hops.

Each modeled hop (Table~\ref{tab:modeled-hops}) adds a flow step from a write
API's payload argument to the corresponding event field or read result, subject
to identifier matching. For SQL, \toolname{} parses the target table from
\path{cursor.execute()} text (\texttt{INSERT}/\texttt{UPDATE} for writes,
\texttt{SELECT} for reads) and links a written value to a later
\path{fetchone}/\path{fetchall} on that table; the file hop matches on the
written path.

\subsubsection{Resource Identifier Resolution and Matching}
\label{sec:impl-identifier-matching}

IaC templates reference resources by logical name, ARN, or deployment-time
variable, while code references the same resource in several syntactic forms.
\toolname{} defines resource identifier extraction
predicates for cloud service write APIs, corresponding to the \emph{source
nodes} of hop edges.
These predicates handle five common forms: (i)~string
literals; (ii)~variables and module-level constants resolved via data-flow;
(iii)~environment
variable lookups, where the key name is treated as the identifier;
(iv)~formatted strings (e.g., f-strings), from which stable literal segments
are extracted; and (v)~function parameters, resolved inter-procedurally by
tracing arguments.

At analysis time, hop predicates match code-level identifiers against
IaC-derived identifier variants using case-insensitive comparison with suffix
tolerance: two identifiers match if they are equal case-insensitively or if one
appears as a suffix of the other, separated by a delimiter. This accommodates IaC templates that use fully qualified ARNs where the code
references only the resource name.

\subsubsection{Dictionary Field-Sensitivity Mitigation}
\label{sec:impl-field-sensitivity}

CodeQL's default taint propagation through Python dictionaries is
field-insensitive: writing a tainted value under one key taints the entire
dictionary object, causing unrelated keys to appear to leak. This is a known
trade-off in taint analysis for dynamic languages~\cite{codeql-github}, with
similar limitations in other Python frameworks such as
Pysa~\cite{pyre_pysa_basics} and Semgrep~\cite{semgrep}.

To mitigate the resulting false positives, \toolname{} introduces a barrier
class that cuts taint at dictionary reads (e.g., \path{d["key"]},
\path{d.get("key")}) when the accessed key is a string literal that does not
match any secret or configuration naming pattern. The barrier is conservative:
it exempts known AWS SDK and event response keys (e.g., \path{SecretString},
\path{Payload}, \path{Body}) and avoids blocking direct call-return subscripts
(e.g., \path{boto3_call()["SecretString"]}), preserving true positive flows.
A more principled alternative, left to future work, is content-sensitive
tracking via custom \path{DataFlow::Content} definitions that bind taint to
individual keys at insertion rather than cutting it reactively at reads,
removing the need for a barrier and its exemption list.

\begin{table}[t]
\centering
\footnotesize
\setlength{\tabcolsep}{4pt}
\renewcommand{\arraystretch}{0.9}
\caption{Flow-level results on \emph{LeakBench} (36 applications).
Exp.: expected flows; Det.: detected flows; TP: true positives; FN: false
negatives. No false positives occur, so overall precision is 100\%; recall is
92.4\% (F1: 96.0\%).}
\label{tab:leakbench-flow-results}
\begin{tabular}{lcccc@{\hspace{1.2em}}lcccc}
\toprule
\textbf{App} & \textbf{Exp.} & \textbf{Det.} & \textbf{TP} & \textbf{FN} &
\textbf{App} & \textbf{Exp.} & \textbf{Det.} & \textbf{TP} & \textbf{FN} \\
\midrule
A1 & 3  & 3  & 3  & 0  & D1 & 0  & 0  & 0  & 0 \\
A2 & 1  & 1  & 1  & 0  & D2 & 0  & 0  & 0  & 0 \\
A3 & 2  & 2  & 2  & 0  & D3 & 0  & 0  & 0  & 0 \\
A4 & 3  & 3  & 3  & 0  & D4 & 0  & 0  & 0  & 0 \\
A5 & 2  & 2  & 2  & 0  & E1 & 0  & 0  & 0  & 0 \\
A6 & 2  & 2  & 2  & 0  & E2 & 0  & 0  & 0  & 0 \\
A7 & 2  & 2  & 2  & 0  & F1 & 4  & 4  & 4  & 0 \\
B1 & 2  & 2  & 2  & 0  & F2 & 4  & 4  & 4  & 0 \\
B2 & 2  & 2  & 2  & 0  & F3 & 4  & 4  & 4  & 0 \\
B3 & 4  & 4  & 4  & 0  & F4 & 10 & 10 & 10 & 0 \\
B4 & 7  & 7  & 7  & 0  & G1 & 3  & 3  & 3  & 0 \\
B5 & 2  & 2  & 2  & 0  & G2 & 3  & 3  & 3  & 0 \\
B6 & 2  & 2  & 2  & 0  & G3 & 6  & 6  & 6  & 0 \\
B7 & 1  & 1  & 1  & 0  & H1 & 1  & 1  & 1  & 0 \\
C1 & 5  & 5  & 5  & 0  & I1 & 1  & 1  & 1  & 0 \\
C2 & 9  & 9  & 9  & 0  & L1 & 2  & 0  & 0  & 2 \\
C3 & 16 & 16 & 16 & 0  & L2 & 3  & 0  & 0  & 3 \\
C4 & 8  & 8  & 8  & 0  & L3 & 4  & 0  & 0  & 4 \\
\midrule
\multicolumn{10}{c}{\textbf{Total:} 118 Expected, 109 Detected, 109 TP, 9 FN} \\
\bottomrule
\end{tabular}
\end{table}

\section{Experimental Evaluation}
\label{sec:eval}
We evaluate \toolname{} using both a controlled benchmark suite and through a
large-scale study of real-world serverless applications. The benchmark
is purpose-built to assess \toolname{}'s capabilities and limitations, since
existing benchmarks~\cite{raffa2025cloudflow,arzt2014flowdroid} target
different vulnerability classes and do not cover sensitive data leakage in
serverless applications.
The real-world study characterizes the prevalence and nature of sensitive
data exposures and infrastructure misconfigurations across public GitHub
repositories.

Our evaluation addresses the following research questions:

\noindent
\textbf{RQ1 (Accuracy):} How accurately does \toolname{} detect known leakage
patterns under controlled conditions, across the supported IaC formats?

\noindent
\textbf{RQ2 (Prevalence):} How commonly do real-world serverless applications
handle sensitive data, and through which sources?

\noindent
\textbf{RQ3 (Exposure):} How often does sensitive data reach exposed sinks,
including across function and service boundaries, and with what precision
does \toolname{} detect it?

\noindent
\textbf{RQ4 (Misconfiguration):} How often are the cloud resources that
receive sensitive data misconfigured?

\noindent
\textbf{RQ5 (Contribution):} What is the improvement cross-service propagation and
misconfiguration-aware gating offer over intra-function analysis?

\noindent
Section~\ref{sec:leakbench} answers RQ1 on the LeakBench benchmark. The
real-world study answers RQ2 in Section~\ref{sec:source-coverage}, RQ3 in
Sections~\ref{sec:exposure-propagation} and~\ref{sec:precision}, RQ4 in
Section~\ref{sec:service-misconfig}, and RQ5 in Section~\ref{sec:ablation};
the text marks each answer in place.

\subsection{LeakBench}
\label{sec:leakbench}

Inspired by CloudBench~\cite{raffa2025cloudflow}, we construct
\emph{LeakBench}, a suite of 36 purpose-built serverless applications
targeting sensitive data leakage scenarios, in which secrets and
security-critical values propagate across functions and cloud services
to reach exposed sinks. Unlike CloudBench, which targets
user-controlled inputs reaching dangerous \emph{execution} sinks,
LeakBench focuses on sensitive \emph{data exposure}.
Each application was generated with LLM assistance and manually
reviewed for correctness and representativeness
(Appendix~\ref{sec:ai-usage}).
Every application ships two equivalent IaC templates, a Serverless Framework
manifest and an AWS SAM template, so the same code can be analyzed under either
format. All 36 applications yield identical results under both formats, confirming
that \toolname{}'s SAM-to-Serverless normalization preserves detection.

The benchmark spans ten categories in four groups
(details in Table~\ref{tab:benchmark-apps} in the Appendix).
Categories~A--C test core detection across
trigger hops, service-mediated store-and-retrieve hops, and multi-hop chains
combining both. Categories~D--E are expected-negative controls: D applies
cryptographic sanitization before each sink and E propagates only non-sensitive
data, so \toolname{} must report nothing in either. Categories~F--I broaden the
source and sink models beyond the core hops. Category~L, for
\emph{limitations}, targets known boundaries of the current implementation, and
every flow in it is missed by construction: personal data carried as free-text
narrative, which falls outside the source models, and credentials leaving
through HTTP client and message-broker libraries we do not model.

Table~\ref{tab:leakbench-flow-results} reports flow-level results addressing
\textbf{RQ1}.
\toolname{} detects all expected flows in the positive categories (A--C and
F--I), reports no flow in the sanitization and non-sensitive controls (D
and~E), and misses only the nine flows in Category~L. Overall, \toolname{}
achieves 100\% precision and 92.4\% recall (F1: 96.0\%) across 118 expected
flows, counted after deduplication (one flow per distinct pair of source and
sink code locations). Recall is reported conservatively: although Category~L
deliberately exercises boundaries that \toolname{} is not designed to handle,
its nine flows remain in the ground truth and count against recall.

\subsection{Real-World Exposure Analysis}
\label{sec:real-world-eval}

To assess the prevalence of sensitive data exposures in practice,
we applied \toolname{} to a large set of
serverless applications hosted on GitHub.
We drew on the repository sets released by prior
benchmarks and
studies~\cite{eskandani2021wonderless,rostamipoor2025LeakLess,
raffa2023awsomepy,polinsky2024grasp}, and ran a custom crawler to
include additional repositories containing AWS Lambda functions.
From this combined set, we retained only repositories with Python-based Lambda
functions and supported IaC configurations, i.e., either a
Serverless Framework manifest (\path{serverless.yml}) or an AWS SAM template
(\path{template.yaml}). This yielded 3,192 valid applications, of
which 2,096 are defined with AWS SAM and 1,096 with the Serverless Framework.
Because \toolname{} targets data propagation \emph{across} functions
and services, we further restricted the study to non-trivial applications that
define more than two Lambda functions and use more than one AWS service. This
resulted in a final set of 1,698 applications, of which 1,131 define an AWS
SAM template and 573 a Serverless Framework manifest; six ship both, so the two
counts overlap rather than partition the set.

\subsubsection{Prevalence of Sensitive Data Sources}
\label{sec:source-coverage}

Addressing \textbf{RQ2},
we examine the prevalence of sensitive data in the analyzed repositories using a
source-only query for the source categories defined in
Table~\ref{tab:sources}, without requiring propagation to a sink.
From the 1,698 analyzed applications, 1,175 (69.2\%) contain at least one
instance of sensitive data. This exceeds the 41.8\% reported over 1,074
repositories by LeakLess~\cite{rostamipoor2025LeakLess}, reflecting our
broader source model (configuration, event-payload, and identity/PII sources
beyond credentials) and our focus on multi-function, multi-service applications
that integrate more external state.
Unless otherwise noted, these 1,175 applications comprise the
sensitive-data corpus used in the remainder of this study.

\begin{figure}[t]
  \centering
  \begin{minipage}[t]{0.49\columnwidth}
    \centering
    \includegraphics[trim={0cm 0cm 0cm 0cm},width=\linewidth]{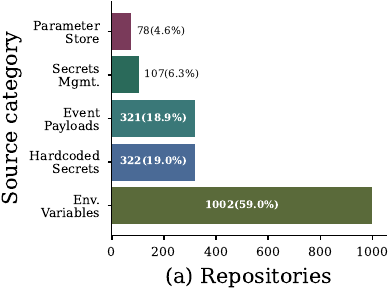}
  \end{minipage}\hfill
  \begin{minipage}[t]{0.49\columnwidth}
    \centering
    \includegraphics[trim={0cm 0cm 0cm 0cm},width=\linewidth]{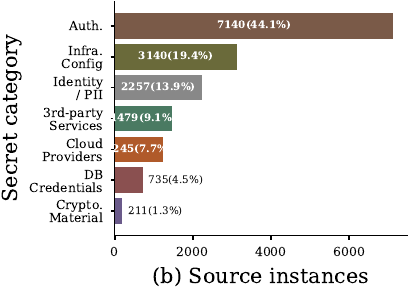}
  \end{minipage}

\caption{Sensitive source prevalence~(a) and category distribution~(b) across the 1,175  applications containing sensitive data.}
  \label{fig:source-overview}
\end{figure}

Figure~\ref{fig:source-overview}(a) shows the distribution of these applications
across source categories (the percentages that follow are relative to all
1,698 analyzed applications).
Environment variables are by far the most common, appearing in 1,002
applications (59.0\%) and indicating that developers frequently store
secrets and configuration directly in function settings; hardcoded secrets
(19.0\%) and event-payload sources (18.9\%) follow.
In contrast, dedicated secret-management services remain rare: AWS Secrets
Manager and SSM Parameter Store together appear in only
9.8\% of applications.

Figure~\ref{fig:source-overview}(b) further breaks down sensitive data by
semantic category. Authentication-related secrets, such as API tokens, access
keys, and credentials, are the most prevalent class at 44.1\%, consistent with
stateless functions that must authenticate with external services on every
invocation. Infrastructure-configuration identifiers and identity/PII attributes
follow, so functions routinely handle both cloud-resource metadata and end-user
data; credentials for third-party services, cloud providers, and databases
account for most of the remainder. Cryptographic material such as SSH keys and
private signing keys is comparatively rare.

\begin{figure*}[t]
  \centering
  \includegraphics[trim={0cm .5cm 0cm .5cm},width=0.9\linewidth]{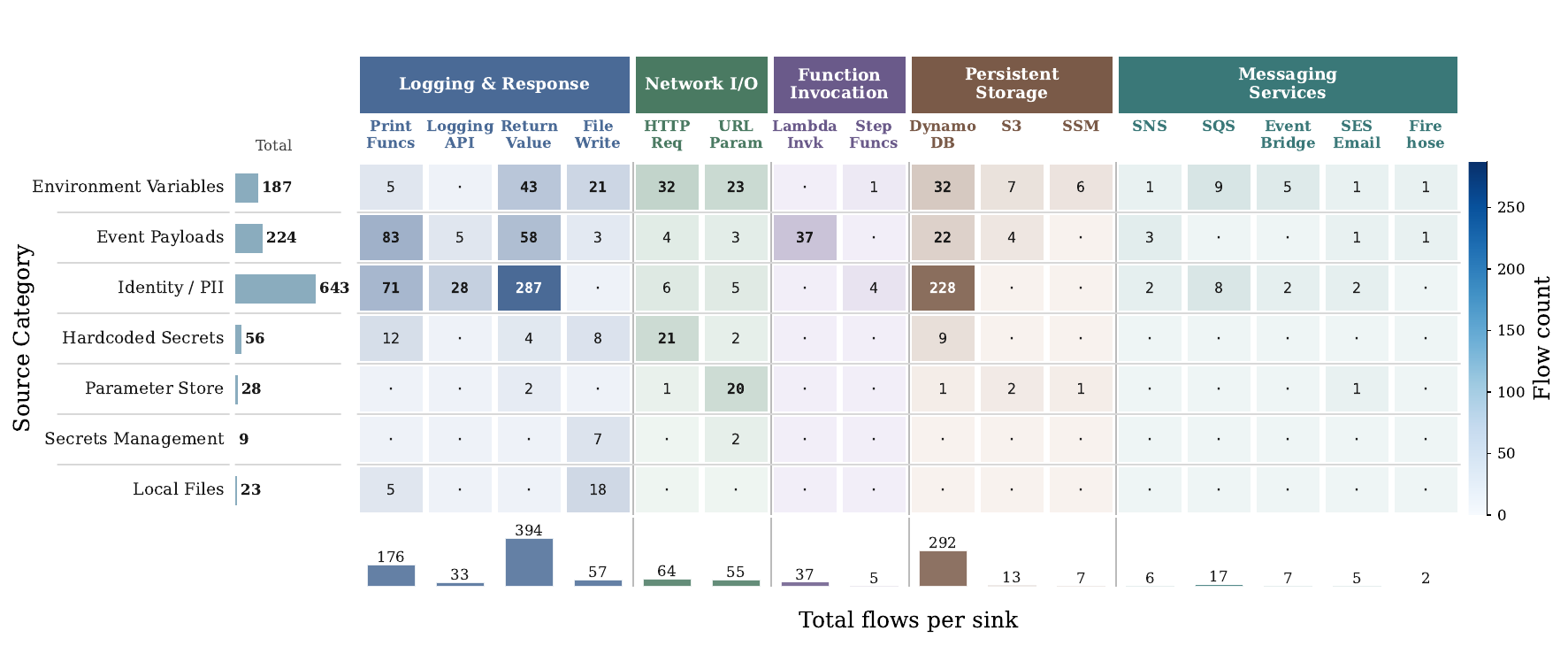}
\caption{Source--sink co-occurrence matrix of 1{,}170 detected
exposure flows.}
  \label{fig:source-sink-matrix}
\end{figure*}
\begin{figure}[t]
  \centering
  \includegraphics[trim={0cm 0.1cm 0cm 0.3cm},width=.7\columnwidth]{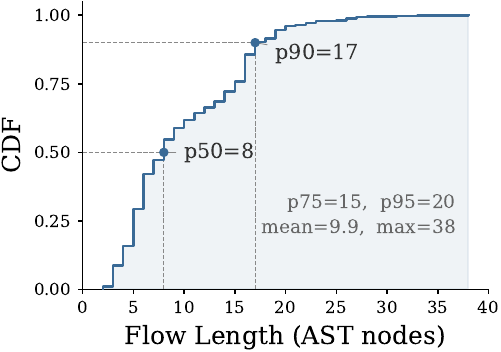}
  \caption{CDF of sensitive data flow lengths ($n{=}1{,}170$ flows).}
  \label{fig:flow-length-cdf}
\end{figure}

\subsection{Exposure Propagation Analysis}
\label{sec:exposure-propagation}
This section, together with Section~\ref{sec:precision}, addresses
\textbf{RQ3}: it
quantifies how frequently sensitive data sources propagate to exposed sinks in
practice, while Section~\ref{sec:precision} assesses detection precision.
Across the 1,175 applications with sensitive data
(Section~\ref{sec:source-coverage}), \toolname{} detects 1,170
flows that propagate from a sensitive source to an exposed sink.
Sensitive data is therefore not merely present in these applications but
reaches sinks that expose it.
In 191 of them it does so at least once.

Figure~\ref{fig:source-sink-matrix} breaks the 1,170 flows down by source and
sink category. Identity and PII attributes, chiefly authenticated identity
claims, are the dominant source class (55.0\%), outweighing every category of
credential combined. Event payloads follow at 19.1\%, and environment
variables and hardcoded values together account for a further fifth of all
flows, consistent with prior reports that
serverless developers keep credentials in function configuration and embed them
directly in
code~\cite{marin2022serverless,permiso2024serverless,rostamipoor2025LeakLess}.
Parameter Store and dedicated secret-management services appear in only 28 and
9 flows, so structured secret storage reduces but does not eliminate leakage
risk.

On the sink side, handler return values are the most common destination (394
flows). These are the most direct exposures: a value serialized into an
externally facing API response reaches the requesting client unless an explicit
authorization check governs the response; returns reaching only an internal
invoker are excluded (Section~\ref{sec:security-sensitive-sinks}). This is the
criterion used to confirm these flows (Section~\ref{sec:precision}), and it
makes returns the dominant confirmed leak class, accounting for 336 of the 880
exposures (38.2\%). Logging and print sinks persist values in log aggregation
platforms such as CloudWatch, where they outlive the request and remain readable
by operators and downstream consumers~\cite{owasp-serverless-top10,
nightfall-observability-leaks,aws-cloudwatch-sensitive-logs}. Values written to
persistent storage remain at rest and, when the resource is misconfigured, can
be extracted long afterwards~\cite{capitalone2019,cloud-storage-buckets,
role-of-misconfigurations,tenable-cloud-report}. Network sinks send data beyond
the application's trust boundary and beyond revocation. Function-invocation and
messaging sinks remain internal unless the destination's own configuration is
insecure, in which case the exposure is a widened attack surface rather than
immediate disclosure.

\subsubsection{Propagation Depth and Hop Distribution}
\label{sec:hop-distribution}

Beyond how many flows cross function or service boundaries,
Figure~\ref{fig:flow-length-cdf} shows the CDF of flow lengths across all 1,170
detected exposure flows. Most exposures are short, with a median of 8 AST
nodes, but the tail reaches 38. Length tracks structure: flows in the longest
decile are non-direct at nearly twice the corpus rate, 80\% against 44\%, so
the longest paths are predominantly the cross-boundary ones that conventional
intra-function analysis cannot follow.

Propagation types divide unevenly. Direct flows are a slight majority at 653
(55.8\%); the remaining 517 (44.2\%) cross at least one function or service
boundary, with service-mediated store-and-retrieve the largest such class
(303), ahead of multi-hop chains (118) and trigger-based invocation (96). Most
cross-boundary flows involve a single hop (399, 77.2\%), 50 involve two or
three, and 68 traverse four or more, the deepest reaching twelve. Together they
exercise six distinct hop mechanisms: DynamoDB and S3 store-and-retrieve, SQL
tables, Lambda invocation, DynamoDB streams, and shared files.

These 517 flows are only reachable via the hop model in
Section~\ref{sec:modeled-hops}; 23 use a shared file rather than a cloud
service. Store-and-retrieve dominates them, and neither CloudFlow models it
nor does it report how SymFlow resolves the resource identities its recovery
depends on (Section~\ref{sec:cloudflow-comparison}). Appendix~\ref{sec:case-studies}
presents two representative multi-hop cases with IaC-defined misconfigurations,
illustrating end-to-end exposure across service boundaries.

\subsubsection{Service Delivery and Misconfiguration Prevalence}
\label{sec:service-misconfig}

Addressing \textbf{RQ4}, we examine where the detected flows deliver sensitive
data and how often the destination service is misconfigured. Of the 1,355 flows
\toolname{} surfaces before misconfiguration gating, 569 (42.0\%) carry
sensitive data into a config-assessed cloud service, namely persistent storage,
messaging, or function invocation, rather than to an always-reported sink such
as a log, an HTTP request, an email, or a delivery stream. \toolname{}
classifies each using the destination's infrastructure definition: 384 reach a
resource its IaC leaves insecurely configured, most often a table without
server-side encryption or fine-grained access control, and the remaining 185
reach a properly secured resource and are not reported. Those 185 are what
gating contributes; a taint analyzer without an exposure model would report
them all.

Table~\ref{tab:service-misconfig} breaks the 569 service-bound flows by
destination. The pattern is not isolated: \textbf{90 of 108 repositories (83\%)}
that deliver sensitive data to a cloud service target at least one
misconfigured resource, so insecure destinations are the norm rather than the
exception. Misconfiguration is also concentrated by destination: persistent
storage accounts for 413 service-bound flows and is insecure in roughly three
quarters of them, usually because DynamoDB tables lack encryption or fine-grained
access control; messaging and invocation destinations carry the remainder and
are misconfigured in fewer than half of those flows. The most common failure is
reliance on default at-rest encryption, creating 214 confirmed leaks across 63
repositories in tables with no customer-managed key.

\begin{table}[t]
\centering
\footnotesize
\caption{Sensitive-data flows delivered to each cloud service and the share
targeting a misconfigured resource.
}
\label{tab:service-misconfig}
\begin{tabular}{lrr}
\toprule
\textbf{Destination service} & \textbf{Flows} & \textbf{Misconfigured} \\
\midrule
DynamoDB            & 383 & 292 (76\%) \\
Lambda (invoke)     & 100 &  37 (37\%) \\
S3                  &  23 &  13 (57\%) \\
SQS                 &  19 &  17 (89\%) \\
SNS                 &  16 &   6 (38\%) \\
EventBridge         &  13 &   7 (54\%) \\
Step Functions      &   8 &   5 (62\%) \\
Parameter Store     &   7 &   7 (100\%) \\
\midrule
\textbf{Total}      & \textbf{569} & \textbf{384 (67.5\%)} \\
\bottomrule
\end{tabular}
\end{table}

\subsubsection{Component Contribution}
\label{sec:ablation}

Addressing \textbf{RQ5}, we quantify how much each part of the analysis
contributes to the reported exposures by enabling one mechanism at a time
(Table~\ref{tab:ablation}). Intra-function analysis alone, the reach of a
conventional code-only taint tracker, confirms 508 leaks. Trigger and
invocation hops add 78 more, and service-mediated store-and-retrieve a further
294, 10 of them through a shared file; store-and-retrieve therefore supplies
close to four times as many confirmed leaks as trigger hops and is the dominant
cross-service mechanism.

Counting both roles of infrastructure code, 676 of the 880 confirmed leaks
(76.8\%) depend on it: 372 traverse a hop that exists only in configuration, a
73\% increase over the code-only baseline, and 322 reach a service whose
exposure only its IaC declares and which a configuration-blind analyzer could
not separate from benign internal delivery. In 10 applications every confirmed
leak crosses a service boundary, so a code-only analyzer reports nothing at all
in them, missing 86 exposures.

Precision falls to 75.2\% as the layers are enabled, because cross-service
flows inherit the engine's record-level over-approximation; excluding that
class raises cross-service precision to 87.7\%
(Section~\ref{sec:precision}), so this is a deliberate recall-favoring trade
rather than a modeling defect.

Misconfiguration-aware gating is a precision filter rather than a detection
layer: it contributes no findings of its own, and suppressing the
secure-destination flows of Section~\ref{sec:service-misconfig} raises
precision from 64.9\% to 75.2\%. \toolname{} therefore models resource exposure
as a first-class flow condition rather than delegating it to a separate
configuration scan.

\begin{table}[t]
\centering
\footnotesize
\caption{Component contribution, enabling one mechanism at a time.
}
\label{tab:ablation}
\begin{tabular}{lrrr}
\toprule
\textbf{Configuration} & \textbf{Flows} & \textbf{TP} & \textbf{Prec.} \\
\midrule
Intra-function only (code-only)  & 653     & 508 & 77.8\% \\
+ trigger and invocation hops    & 751     & 586 & 78.0\% \\
+ service-mediated hops          & 1{,}170 & 880 & 75.2\% \\
\midrule
Full, without misconfig.\ gating & 1{,}355 & 880 & 64.9\% \\
Full, with misconfig.\ gating    & 1{,}170 & 880 & 75.2\% \\
\bottomrule
\end{tabular}
\end{table}

\subsection{Manual Precision Evaluation}
\label{sec:precision}

Addressing the precision component of \textbf{RQ3}, we manually reviewed all
1,170 detected flows in full source context, labeling each as a
\emph{true positive} or \emph{false positive} using a rubric derived from our
threat model (Section~\ref{sec:threatmodel}): a flow counts only when a
sensitive value reaches an exposing sink. Flows whose reachability depends on
deployment-time values are treated as false positives, yielding a conservative
lower bound. To make review tractable, an LLM-based agent proposed a label and
rationale for each flow as triage aid (Appendix~\ref{sec:ai-usage}); the
authors then inspected every case, overrode disagreements, and resolved them by
consensus. All labels and rationales are released with the artifact.

Across the reported leak set, 880 of 1,170 flows are confirmed true positives
and 290 are false positives, resulting in \textbf{75.2\%} precision on the full dataset
(Table~\ref{tab:fp-breakdown}). Direct flows achieve 508/653 (77.8\%), while
cross-service flows achieve 372/517 (72.0\%). The loss is concentrated in
longer chains, where flows with two or more hops fall to 39.0\%. Crossing a
single boundary costs nothing, with one-hop flows reaching 81.7\%.
About 68\% of those multi-hop false positives belong to class~(a)
below, where record over-approximation compounds at each store-and-retrieve
step. Excluding that class raises cross-service precision to 372/424 (87.7\%),
so the exposures \toolname{} uniquely surfaces are largely genuine.

\begin{table}[t]
\centering
\footnotesize
\caption{Categorization of the 290 false positives.
}
\label{tab:fp-breakdown}
\begin{tabular}{@{}>{\raggedright\arraybackslash}p{6.7cm}>{\raggedleft\arraybackslash}p{0.5cm}>{\raggedleft\arraybackslash}p{.8cm}@{}}
\toprule
\textbf{False-positive category} & \textbf{Flows} & \textbf{\%} \\
\midrule
\multicolumn{3}{l}{\textit{(a) Inherited CodeQL engine limitation}} \\
\cmidrule(lr){1-3}
Container and record over-approximation (field-insensitive) & 127 & 43.8\% \\
\midrule
\multicolumn{3}{l}{\textit{(b) \toolname{} modeling imprecision}} \\
\cmidrule(lr){1-3}
Unresolved resource identifier (hop matched in error)     &  26 &  9.0\% \\
Non-sensitive source identifier                           &  37 & 12.8\% \\
Missed sanitizer (value de-identified before the sink)    &   3 &  1.0\% \\
\cmidrule(lr){1-3}
\quad\textit{Subtotal}                                    &  66 & 22.8\% \\
\midrule
\multicolumn{3}{l}{\textit{(c) Traced correctly; benign under threat model}} \\
\cmidrule(lr){1-3}
Self-authentication to the source's own provider          &  34 & 11.7\% \\
Delivered only to the data subject or required recipient  &  50 & 17.2\% \\
No new exposure (local round-trip)                        &   9 &  3.1\% \\
\cmidrule(lr){1-3}
\quad\textit{Subtotal}                                    &  93 & 32.1\% \\
\midrule
Unclassified                                              &   4 &  1.4\% \\
\midrule
\textbf{Total} & \textbf{290} & \textbf{100\%} \\
\bottomrule
\end{tabular}
\end{table}

\paragraph{Inherited CodeQL Engine Limitation} The largest class is the
field-insensitivity described in Section~\ref{sec:impl-field-sensitivity}, here
applied to cloud records: a write to one attribute appears to reach a read of
another. It takes two forms. In 93 of these false positives a
whole record crosses a function boundary and the consumer reads a different
attribute of that record than the one written. The other 34 involve no hop at
all: a dict or
tuple is tainted wholesale inside one function and the sink consumes a sibling
member. That second form matters because it shows the defect is not an artifact
of our hop model, but the engine over-approximates containers wherever they occur. Our key-name barrier applies where a
record is read with a string-literal key, so these flows fall outside its scope
rather than defeating it: the consumer instead iterates the record, passes the
attribute name to a helper, or reaches it through an SDK response key the
barrier exempts. Excluding this class yields 880/1{,}043 = \textbf{84.4\%}, the
ceiling set by the engine's default propagation. That ceiling is not inherent:
the content-sensitive tracking proposed in that section would remove the class
while leaving the hop model, and hence cross-service recall, intact.

\paragraph{\toolname{} Modeling Imprecision} Unresolved resource identifiers account for 26 flows. Physical resources are rarely resolvable statically, so a hop pairs producer and consumer by identifier name; the match is spurious when the same name denotes different deployed resources or when both endpoints touch the same table through independent queries. The pair then lands on a different bucket, table, or the function's own idempotency entry. These false positives are attributable to our model; the remainder are counted against the engine in class~(a). The boundary is approximate, since a consumer reading a different value than the one written is consistent with either a real hop read at the wrong attribute or a hop that should not exist. \emph{Non-sensitive source identifiers} are values whose names match our patterns but are not sensitive in context (status and message strings, service-assigned identifiers, public client and endpoint identifiers), a cost inherent to pattern-based classification (Section~\ref{sec:sensitive-sources}). All three missed sanitizers are the same construct in a single application: an identifying attribute is reduced to a coarser value that no longer identifies a person and is used as a tenant key, but \toolname{} does not treat the reduction as sanitizing.

\paragraph{Traced Correctly/Benign under Threat Model} The rest are
benign exposures, e.g., a credential sent to its own
provider's endpoint, data returned only to the authenticated subject it belongs
to, or local files rewritten in place.
We count them as false positives rather than excluding them.
Separating tracing accuracy from security relevance, 973 of the 1,170
reported flows (83.2\%) are correctly traced dataflows (880 exposures and 93
benign flows); we nevertheless retain the stricter exposure precision of
75.2\% as the headline figure.

\begin{table}[t]
\centering
\footnotesize
\caption{\toolname{} vs.\ CloudFlow~\cite{raffa2025cloudflow} and
SymFlow~\cite{wang2026symflow} on AWSomePy~\cite{raffa2023awsomepy}.}
\label{tab:cloudflow-comparison}
  \vspace{-6pt}
\begin{tabular}{>{\raggedright\arraybackslash}p{2.7cm}>{\raggedleft\arraybackslash}p{1.25cm}>{\raggedleft\arraybackslash}p{1.25cm}>{\raggedleft\arraybackslash}p{1.25cm}}
\toprule
 & \textbf{\toolname{}} & \textbf{CloudFlow} & \textbf{SymFlow} \\
\midrule
Repos analyzed              & 133    & 104 & 104 \\
Repos filtered out          & 12     & 41  & 41  \\
Precision                   & 84.8\% & n/r & 84.6\% \\
\midrule
\multicolumn{4}{@{}l}{\textit{Confirmed findings (disjoint classes)}} \\
Sensitive data exposure     & 28     & ---  & ---  \\
Code injection              & ---    & 7    & \multirow{2}{*}{14} \\
Traceback disclosure        & ---    & 4    &      \\
\bottomrule
\end{tabular}
\end{table}

\subsection{Comparison with Previous Works}
\label{sec:cloudflow-comparison}

CloudFlow~\cite{raffa2025cloudflow} and SymFlow~\cite{wang2026symflow} are the
closest related systems. All three parse IaC to recover trigger relationships
and resource definitions, but differ in objective and method.

\paragraph{Disjoint Objectives}
Both systems target injection-style vulnerabilities, tracking untrusted
input to dangerous execution
sinks~\cite{raffa2025cloudflow,wang2026symflow}. \toolname{} instead tracks
sensitive data to externally accessible resources and identifies exposure from the
deployed configuration.
Both prior systems are evaluated on AWSomePy~\cite{raffa2023awsomepy}, a collection
of 145 real serverless applications, and we therefore evaluate \toolname{} on
the same collection. SymFlow is additionally evaluated on CloudBench, the seeded
microbenchmark released with CloudFlow~\cite{raffa2025cloudflow}, whose seeded
defects are injection vulnerabilities rather than sensitive-data exposures, so
AWSomePy is the only dataset the three systems share.
Even on that shared dataset, the finding classes remain disjoint
(Table~\ref{tab:cloudflow-comparison}), and counts and precision are not
directly comparable.

\paragraph{Analysis Method}
The three systems differ in what they can reach. CloudFlow rewrites the
application so an existing analyzer (Pysa) sees a synchronous program,
injecting handler calls along trigger relationships~\cite{raffa2025cloudflow}.
Its inter-function reach is therefore exactly the trigger relation, excluding
writes that trigger no handler and propagation through shared files.
SymFlow reaches further, building an Event Dependency Graph (EDG) over handlers
and resources and validating candidate chains by symbolically executing them on
LLM-generated event payloads against simulated cloud
services~\cite{wang2026symflow}. \toolname{} leaves the source unchanged and
adds IaC-derived taint-propagation steps to CodeQL that join a producer's write
to a consumer's read on the same
resource: a unified capture of propagation through triggers, cloud
services, and shared files.

SymFlow treats propagation through a shared cloud resource as runtime-dependent
and validates it using symbolic execution~\cite{wang2026symflow}. Yet the
resource identity is fixed statically by the deployment configuration: when one
function writes to a table and another reads it, both references resolve to the
same resource. \toolname{} establishes this without execution,
confirming 284 such leaks across 31 applications. The runtime uncertainty is
whether the consumer retrieves the producer's value. SymFlow addresses this by
replaying both operations against simulated resource state. Instead, we
over-approximate, adding a hop whenever producers and consumers access the same
resource, with the precision cost reported in Section~\ref{sec:precision}.

SymFlow's EDG and our hop model recover similar resource-mediated connectivity,
but their second stages differ. SymFlow symbolically executes EDG chains to
test feasibility, whereas \toolname{} uses deployed configurations to determine
whether arriving data is exposed; neither subsumes the other. SymFlow's
execution cannot exceed its EDG, whose description does not specify how
API-level references resolve to declared IaC resources,
or whether a read retrieves a prior write;
those questions are deferred to simulated state.
\toolname{} shares with CloudFlow two limits,
CodeQL/Pysa field-insensitivity~\cite{pyre_pysa_basics}
and reconciliation of code references with IaC
declarations, quantified in Section~\ref{sec:precision}. SymFlow reports
neither.

\paragraph{Results on AWSomePy}
Of those 145 repositories, CloudFlow and SymFlow evaluate 104 and \toolname{}
133, the remaining 12 being unavailable or lacking IaC. We report 33 exposure
flows, 28 confirmed, reaching 84.8\% precision
(Table~\ref{tab:cloudflow-comparison}). Confirmed findings include Cognito
attributes written to a table exposed by a cross-account wildcard policy, and a
job handle for a completed medical transcript returned in an unauthenticated API
response. These are complementary to CloudFlow's injection and stack-trace disclosure
vulnerabilities and do not overlap on the shared dataset.

The three sets of counts are not commensurable: each precision is measured
against its own system's notion of a finding, and SymFlow's counts propagation
of sensitive information that its evaluation states need not be exploitable.
CloudFlow publishes no precision, and its data does not determine one, since 64
of its 205 flows are classified ``Potential Vulnerability'' and left
unresolved.

\section{Discussion}
\label{sec:discussion}

\paragraph{Generalizability}
\label{sec:generalizability}

\toolname{} runs on CodeQL, whose cross-language taint-tracking interface makes
new runtime support primarily an SDK-modeling task.
To validate this, we built a Node.js
extension reusing the analysis structure and IaC pipeline, modeling only
JavaScript AWS SDK sources and sinks and omitting inter-function hops.
On 106 JavaScript serverless applications it detected 111
intra-function sensitive flows, confirming that the core analysis transfers
with limited language-specific adaptation.
The IaC analyzer is likewise extensible: its trigger-predicate and
misconfiguration-annotation schema is format-independent, so supporting
Terraform requires only a new template parser.

\paragraph{Limitations}
\label{sec:limitations}

\toolname{} models AWS service interactions through Boto3, so egress and
inter-function transfers via unmodeled libraries, including third-party HTTP
clients and message brokers (LeakBench Categories~L2--L3), are missed; adding
source, sink, and hop definitions addresses these gaps. Misconfiguration-aware
reporting requires a parseable Serverless Framework or AWS SAM template;
missing templates, runtime-injected values, and resources provisioned outside
IaC cannot be assessed, so we report all flows regardless of configuration
status, trading precision for recall when IaC coverage is incomplete.

Two sources of imprecision are only partially mitigated. For sources that
arrive through generic access mechanisms, sensitivity is inferred from
identifier names, which both matches names that are not sensitive in context
(Section~\ref{sec:precision}) and misses values carrying no identifier at all,
such as personal data in free-form text (LeakBench Category~L1). Record-level
over-approximation is reduced by our key-name barrier but not eliminated, and
per-key taint tracking across function boundaries remains future work.

Missed flows cannot be ruled out from real-world repositories alone, since the
complete set of sensitive flows in each application is unknown; LeakBench
measures recall against pre-defined expected flows instead, though its
annotations are our own and Category~L bounds the gaps we know of.
Finally, our corpus is restricted to
public GitHub applications written in Python for AWS with more than two
functions and more than one service. That filter is deliberately non-random,
selecting the applications in which cross-boundary propagation is likeliest, so
our figures characterize that population.

\section{Related Work}
\label{sec:relatedwork}

\paragraph{Static Analysis of Serverless Applications}
Taint-based static analysis is well established for web, mobile, and
scripting languages~\cite{arzt2014flowdroid,jovanovic2006pixy}. Tools such
as Pysa~\cite{pyre_pysa_basics} and Semgrep~\cite{semgrep} support Python
taint analysis but do not model serverless cross-service flows.
Raffa et al. propose inter-service data-flow analysis for serverless
applications, first with manually injected handler
calls~\cite{raffa2024interservice} and later via
CloudFlow~\cite{raffa2025cloudflow}, which transforms event-driven programs
into synchronous equivalents and derives source and sink models from API
documentation and IaC permissions to detect injection and stack-trace
disclosure. SymFlow~\cite{wang2026symflow} extends that line by pairing
an IaC-derived event dependency graph with symbolic execution, validating
candidate event chains while retaining CloudFlow's injection threat model.
Obetz et al.~\cite{obetz2019static} combine IaC information with source-code
analysis to build static call graphs for AWS Lambda applications, establishing
which functions can invoke one another rather than what data crosses between
them.
Growlithe~\cite{growlithe} reasons about serverless security through
developer-provided policy labels and access-control specifications.
In contrast, \toolname{} performs native taint tracking augmented with
IaC-derived facts, recovering resource-mediated propagation alongside
trigger-defined chains and gating managed-resource sinks on the destination's
configuration, without code rewriting or developer annotations.

\paragraph{Serverless Security Enforcement}
Several systems enforce serverless security properties at runtime rather than
detecting exposures statically. Trapeze~\cite{trapeze} sandboxes unmodified
serverless functions with dynamic information flow control, enforcing a security
lattice on data observation and emission.
Valve~\cite{valve} provides workflow-centric taint tracking via per-container
agents that proxy network requests, detecting multi-hop exfiltration across
function invocations.
SCIFFS~\cite{sciffs} applies decentralized information flow control to
multi-tenant serverless analytics workflows. WILL.IAM~\cite{datta2020WorkflowIAM}
enforces workflow-aware access control via a permissions graph over function
transitions. LeakLess~\cite{rostamipoor2025LeakLess} protects sensitive data
against memory disclosure through selective in-memory encryption.
These systems complement \toolname{}, which acts statically before
deployment to identify paths where sensitive data reaches an exposing sink or a
misconfigured resource.

\paragraph{Misconfiguration-Driven Secret Exposure}
Misconfiguration is a major cause of cloud data
exposure~\cite{continella_hole_bucket_2018,marin2025hidden,elyadmani2025filekeysremoved}.
LambdaGuard~\cite{lambdaguard}, GRASP~\cite{polinsky2024grasp}, and
SlsDetector~\cite{slsdetector} detect misconfigured Lambda settings, overly
permissive IAM paths, and serverless configuration flaws, respectively, but
none connect these findings to sensitive data flows.
KubeKeeper~\cite{rostamipoor2025kubekeeper} addresses Kubernetes secret leakage
through encryption and access control.
\toolname{} instead connects sensitive data flows to insecure or externally
accessible resources, enabling exposure-aware detection rather than
misconfiguration auditing.

\section{Conclusion}
\label{sec:conclusion}

We presented \toolname{}, a static analysis framework that detects sensitive
data leakage in distributed serverless applications by combining taint
tracking with IaC-derived execution semantics and resource security
configuration.
Unlike conventional code-only analyses, \toolname{} tracks
sensitive data across the implicit cross-function and cross-service
propagation paths that characterize serverless architectures, and reports a
flow when sensitive data reaches a sink that inherently exposes it or a
managed resource whose own IaC leaves it exposed.
This joint reasoning over code and
infrastructure enables \toolname{} to identify exposures that are otherwise
invisible.
We implemented \toolname{} on top of CodeQL for Python-based AWS Lambda
applications deployed with the Serverless Framework and AWS SAM, and evaluated it on a
purpose-built benchmark and through a large-scale study of 1,698 real-world
serverless repositories. \toolname{} detects 1,170 leakage flows, 880 of
them manually confirmed (75.2\% precision), and is readily extensible to
other languages and deployment frameworks.

\section*{Ethical Considerations}
\addcontentsline{toc}{section}{Ethical Considerations}
\label{sec:ethics}

We collected 3,192 serverless applications, drawn from repository sets released
by prior serverless studies and from a crawler we ran over GitHub, and cloned
each to run the analysis; 1,698 of them meet the non-triviality criteria of
Section~\ref{sec:real-world-eval} and form the analysis set. For the comparison
against prior systems we additionally analyzed the 145-repository AWSomePy
corpus, 83 of which lie outside that set. All of these repositories are
publicly accessible, and none was accessed beyond its publicly visible
contents. \toolname{} performs static analysis exclusively at the source code
level: it does not execute any code, deploy any application, or collect runtime
information, so no cloud resource belonging to a third party was ever
contacted. LeakBench consists entirely of purpose-built applications written by
the authors and contains no real user data. This work involves no human
subjects, and no IRB approval was required.

Analysis outputs are structural flow descriptions: source identifiers, sink
kinds, and propagation paths. For most source classes the recorded identifier
is a variable, parameter, or resource name rather than a value. The exception
is the hardcoded-secret class, where the identifier is by construction the
matched literal itself. Such literals are already committed to the public
repositories they were read from, and we neither validated any of them against
a live service nor used them for any other purpose. We report only aggregate
statistics in the paper, and we redact these literals from the released
artifact so that reproduction does not require redistributing them.

Our study identified sensitive data exposure flows in 191 repositories. We did
not pursue individual disclosure. The findings describe architectural and
configuration patterns rather than directly exploitable vulnerabilities: a
reported flow reaches a resource that the application's own public
infrastructure template already declares as insecure or externally accessible,
and \toolname{} produces neither exploit inputs nor proof-of-concept payloads.
No finding was exploited or otherwise acted upon. Given that every input and
every observation is drawn from already-public material, we judged aggregate
reporting the proportionate course, consistent with established practice for
large-scale measurement of open-source repositories.

\section*{Generative AI Usage}
\label{sec:ai-usage}

All generative AI use in this work was with Anthropic's Claude Opus 5. The
authors disclose the following uses during the preparation of this paper.
First, the model was used to suggest minor wording improvements to
author-written prose and to assist with utility scripting for figure rendering
and table formatting. Second, as part of constructing \textsc{LeakBench}
(Section~\ref{sec:leakbench}), the model was used to draft candidate
serverless applications conforming to author-specified category
templates; every generated application was manually reviewed, edited,
and validated by the authors against the expected
trigger, source, and sink behavior before inclusion. Third, in the
manual precision evaluation, a Claude-based agent generated per-flow
summaries with proposed labels that were used solely as a triage aid;
the labeling protocol, under which the authors adjudicated every flow
directly against the source evidence, is described in
Section~\ref{sec:precision}. The assistant was not involved
in the conception of the research problem, the design of \toolname{},
the formulation of research questions, or the interpretation of
quantitative or qualitative results. The bibliography was assembled and
verified by the authors without AI assistance, and every figure reported in
the paper is recomputed from the released data by a script included in the
artifact.

\bibliographystyle{IEEEtran}
\bibliography{main}

\appendices

\begin{table}[!htbp]
\centering
\footnotesize
\renewcommand{\arraystretch}{1.15}
\begin{tabular}{@{}p{3cm}p{5.2cm}@{}}
\toprule
\textbf{Category} & \textbf{Example Patterns} \\
\midrule
Authentication & \texttt{*\_PASSWORD}, \texttt{*\_PASSWD}, \texttt{*\_TOKEN},
\texttt{*\_SECRET}, \texttt{*\_CREDENTIAL}, \texttt{*\_AUTH}, \texttt{BEARER\_*}
\\
\specialrule{0.1pt}{2pt}{2pt}
Cryptographic Material & \texttt{*\_PRIVATE\_KEY}, \texttt{*\_SIGNING\_KEY},
\texttt{*\_ENCRYPTION\_KEY}, \texttt{SSH\_KEY}, \texttt{*\_HMAC\_SECRET},
\texttt{*\_JWT\_SECRET} \\
\specialrule{0.1pt}{2pt}{2pt}
Cloud Providers & \texttt{AWS\_ACCESS\_KEY}, \texttt{AWS\_SECRET\_*},
\texttt{GCP\_*\_KEY}, \texttt{AZURE\_*\_SECRET}, \texttt{FIREBASE\_*} \\
\specialrule{0.1pt}{2pt}{2pt}
Database Credentials & \texttt{*\_DB\_PASSWORD}, \texttt{*\_CONNECTION\_STRING},
\texttt{MONGO\_*\_PWD}, \texttt{REDIS\_PASSWORD} \\
\specialrule{0.1pt}{2pt}{2pt}
Third-party Services & \texttt{STRIPE\_*\_KEY}, \texttt{GITHUB\_TOKEN},
\texttt{SLACK\_*\_TOKEN}, \texttt{TWILIO\_AUTH\_*}, \texttt{SENDGRID\_API\_KEY}
\\
\specialrule{0.1pt}{2pt}{2pt}
Infrastructure Config & \texttt{*\_BUCKET\_NAME}, \texttt{*\_QUEUE\_URL},
\texttt{*\_TABLE\_NAME}, \texttt{*\_TOPIC\_ARN}, \texttt{LAMBDA\_FUNCTION\_*},
\texttt{*\_STATE\_MACHINE\_ARN} \\
\bottomrule
\end{tabular}
\caption{Categories of naming patterns used to identify sensitive configuration
values and security-relevant identifiers.}
\label{tab:secret-patterns}
\end{table}

\begin{table*}[t]
\centering
\scriptsize
\caption{AWS service APIs modeled by \toolname{}. Write APIs are producer
operations; their resource identifier argument is the event key used to
correlate with IaC-derived triggers. Read APIs capture consumer operations
or event-delivered handler inputs. Relational-database (SQL) and file-mediated
hops follow the same write--read model and are described in the text.}
\renewcommand{\arraystretch}{1.1}
\setlength{\tabcolsep}{4pt}
\begin{tabular}{@{}p{1.5cm}p{3.3cm}p{3.65cm}p{1.5cm}p{3.3cm}p{3.65cm}@{}}
\toprule
\textbf{Service} & \textbf{Write API} & \textbf{Read API / Event} &
\textbf{Service} & \textbf{Write API} & \textbf{Read API / Event} \\
\midrule
\textbf{Lambda} &
\texttt{invoke(FunctionName, Payload)} &
Event: \texttt{event} &
\textbf{DynamoDB} &
\texttt{put\_item(TableName, Item)} \newline \texttt{update\_item(\allowbreak TableName,...)} &
\texttt{get\_item()}, \texttt{query()}, \texttt{scan()} \newline Event: \texttt{event[Records]\allowbreak[*]\allowbreak[dynamodb]} \\
\specialrule{0.1pt}{2pt}{2pt}
\textbf{SQS} &
\texttt{send\_message(QueueUrl, Body)} &
\texttt{receive\_message(QueueUrl)} \newline Event: \texttt{event[Records]\allowbreak[*]\allowbreak[body]} &
\textbf{SSM} &
\texttt{put\_parameter(Name, Value)} &
\texttt{get\_parameter(Name)} \newline \texttt{get\_parameters(Names)} \\
\specialrule{0.1pt}{2pt}{2pt}
\textbf{S3} &
\texttt{put\_object(Bucket, Key, Body)} &
\texttt{get\_object(Bucket, Key)} \newline Event: \texttt{event[Records]\allowbreak[*]\allowbreak[s3]} &
\textbf{EventBridge} &
\texttt{put\_events(\allowbreak EventBusName, Detail)} &
Event: \texttt{event[detail]} \\
\specialrule{0.1pt}{2pt}{2pt}
\textbf{SNS} &
\texttt{publish(TopicArn, Message)} &
Event: \texttt{event[Records]\allowbreak[*]\allowbreak[Sns]\allowbreak[Message]} &
\textbf{Step Funcs.} &
\texttt{start\_execution(Arn, input)} &
Event: \texttt{event} \\
\bottomrule
\end{tabular}
\label{tab:modeled-hops}
\end{table*}

\section{IaC Fact Generation Pipeline}
\label{sec:appendix-iac}

\begin{figure}[t]
  \centering
  \includegraphics[trim={2.2cm .8cm 2.2cm .8cm},width=0.8\linewidth]{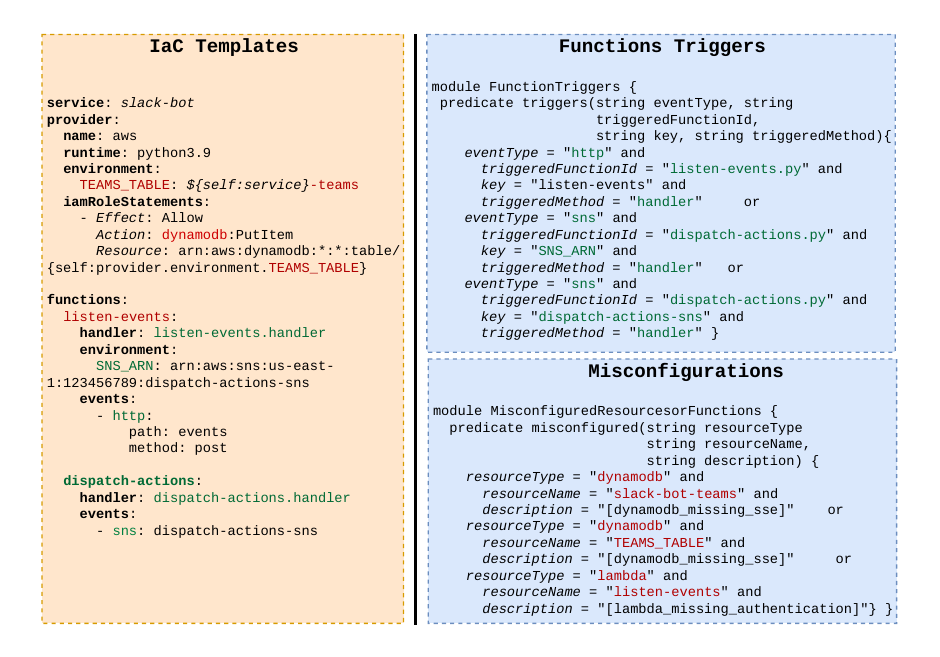}
  \caption{
  IaC fact generation pipeline applied to a simplified Serverless Framework
  template, producing trigger predicates and misconfiguration annotations.
  }
  \label{fig:iac-analyzer}
\end{figure}

Figure~\ref{fig:iac-analyzer} illustrates the pipeline on a service named
\path{slack-bot}, whose template defines \path{listen-events}, triggered by
HTTP POST, and \path{dispatch-actions}, triggered by an SNS topic. Two
indirections make the example representative: the topic ARN is exposed to code
through the environment variable \path{SNS_ARN}, and a DynamoDB table name is
written as the expression \path{${self:service}-teams}, which the pipeline
resolves to \path{slack-bot-teams}.

The generated \path{FunctionTriggers} predicate therefore carries two facts for
\path{dispatch-actions}, one keyed by the literal topic name and one by the
\path{SNS_ARN} alias, so a code-level reference in either form is matched. The
\path{MisconfiguredResourcesorFunctions} predicate records the security
properties read from the same template: the table lacks server-side encryption
(\path{dynamodb_missing_sse}) and \path{listen-events} lacks authentication
(\path{lambda_missing_authentication}).

\section{Sensitive Data Leakage Case Studies}
\label{sec:case-studies}

To illustrate the exposures \toolname{} detects, we present three case studies
from the real-world analysis: the first is recovered only through IaC-resolved
cross-function invocation, and the remaining two only through
misconfiguration-aware classification of the destination.

\subsection{Authorization Token Forwarded Across Functions and Logged}
\label{sec:cs-invoke}

In the \path{sweishere/api-users} application~\cite{sweishere_api_users}, a
user-facing handler forwards the caller's authorization token to a separately
deployed token-validation function, which then logs the token in plaintext.
The \path{changePassword} handler reads the \path{Authorization} header from
the incoming request and invokes the \path{ValidateToken} function, passing
the token in the invocation payload (Listing~\ref{lst:cs-invoke-caller}).
The invocation target is not a static reference: it is a function name
assembled at runtime from the \path{SERVICE_NAME} and \path{STAGE} environment
variables. The \path{ValidateToken} handler receives the token from that
payload and prints it verbatim to CloudWatch
(Listing~\ref{lst:cs-invoke-callee}).

\begin{lstlisting}[
  language=Python, caption={Authorization token forwarded to a
  runtime-named function (\texttt{changePassword.py}, abridged).},
  label=lst:cs-invoke-caller,
  basicstyle=\ttfamily\footnotesize, xleftmargin=2em,
  framexleftmargin=1.5em]
def lambda_handler(event, context):
    headers = event.get('headers', {})
    token = headers.get('Authorization')
    lambda_client = boto3.client('lambda')
    payload = {"token": token, ...}
    # invocation target assembled at runtime
    lambda_function_name = (
        f"{os.environ['SERVICE_NAME']}-"
        f"{os.environ['STAGE']}-ValidateToken")
    invoke_response = lambda_client.invoke(
        FunctionName=lambda_function_name,
        InvocationType='RequestResponse',
        Payload=json.dumps(payload))
\end{lstlisting}

\begin{lstlisting}[
  language=Python, caption={Forwarded token received and logged verbatim
  (\texttt{ValidateToken.py}, abridged).},
  label=lst:cs-invoke-callee,
  basicstyle=\ttfamily\footnotesize, xleftmargin=2em,
  framexleftmargin=1.5em]
def lambda_handler(event, context):
    token = event.get('token')  # from payload
    print(f"Recibido ..., token: {token}")
\end{lstlisting}

To connect the two handlers, \toolname{} resolves the runtime-constructed
name \path{f"{SERVICE_NAME}-{STAGE}-ValidateToken"} to the function whose
handler is \path{ValidateToken.lambda_handler} in the Serverless Framework
template, and links the invocation payload to the callee's \path{event}
parameter.

A code-only analysis sees only an opaque
\path{lambda_client.invoke(FunctionName=<string>)} call and cannot tell which
source file implements the target, so the token's path into an application log
stays invisible without the IaC function definitions. Unlike the S3 case study below,
this exposure does not depend on the security posture of any resource: a live
authorization token written to a log is an unconditional credential leak that
any principal with log-read access can replay.

\subsection{SSH Password Persisted in Misconfigured S3 Bucket}
\label{sec:cs-s3}

In the \path{maryvilledev/serverless-ssh}
application~\cite{maryvilledev_serverless_ssh}, a Lambda function receives an
SSH password from the event payload and writes it in plaintext to an S3 bucket
(\path{CRED_BUCKET}) intended for credential storage. The bucket is severely
misconfigured: it lacks server-side encryption (SSE), does not enforce secure
transport (HTTPS), has block-public-access disabled, and grants overly broad
access permissions. Such storage misconfigurations are a well-documented
real-world source of secret leakage~\cite{elyadmani2025filekeysremoved}.
Listing~\ref{lst:cs-s3-store} shows the relevant code.

\begin{lstlisting}[
  language=Python, caption={SSH password written to a misconfigured
  S3 bucket (\texttt{handler.py}, abridged).},
  label=lst:cs-s3-store,
  basicstyle=\ttfamily\footnotesize, xleftmargin=2em,
  framexleftmargin=1.5em]
def run_ssh_command(event, context):
    event_id = context.aws_request_id
    client = get_ssh_client(
        event.get('user'),
        event.get('password'),
        event.get('host'),
        event.get('port', 22),
        event.get('key'))
    # ... script execution omitted ...
    if event.get('password'):
        s3.put_object(
            Body=bytes(event.get('password')),
            Bucket=os.getenv('CRED_BUCKET'),
            ContentType='text/plain',
            Key=event.get('host')+'.password')
\end{lstlisting}

The credential is therefore neither protected at rest nor adequately
restricted from unauthorized access.

Detecting this exposure requires resolving the
\texttt{CRED\_BUCKET} environment variable to the corresponding
IaC-defined S3 resource and evaluating its configuration posture.
A code-only analysis would observe the S3 write but could not
determine that the target bucket lacks basic confidentiality
safeguards, underscoring the necessity of joint code--IaC analysis.

\subsection{Approval Token Published to an Unencrypted Topic}
\label{sec:cs-sns}

The third case is drawn from a published reference application for a managed
data-classification pipeline, of the kind developers adapt rather than write
from scratch. When its scanner flags stored objects as sensitive, a Lambda
function requests human review by publishing a notification to an SNS topic,
embedding a single-use approval token from the event payload directly in the
approve and deny URLs it carries (Listing~\ref{lst:cs-sns}). The token is a
capability rather than an identifier: whoever holds it decides whether the
flagged data is released downstream or quarantined. The application's own
template declares that destination in two lines,
\texttt{SNSApprovalTopic:} \texttt{Type:\ AWS::SNS::Topic}, with no properties
at all, and a topic carries no server-side encryption unless a key is named.

Neither half of the analysis suffices alone. The destination is reached through
\texttt{os.environ['snsTopicArn']}, so the code names no resource; resolving
that variable against the template is what identifies the topic and surfaces
its absent encryption setting. A code-only analysis would see a publish to an
unknown destination, and a configuration-only check a topic without encryption
and no reason to believe anything sensitive reaches it.

\begin{lstlisting}[
  language=Python, caption={Approval token embedded in a notification published
  to an unencrypted topic (\texttt{triggerManualApproval.py}, abridged).},
  label=lst:cs-sns,
  basicstyle=\ttfamily\footnotesize, xleftmargin=2em,
  framexleftmargin=1.5em]
def lambda_handler(event, context):
    api_allow_endpoint = os.environ['apiAllowEndpoint']
    sns_topic_arn = os.environ['snsTopicArn']
    response = sns_client.publish(
        TopicArn = sns_topic_arn,
        Message = f'Approve: {api_allow_endpoint}'
            f'?token={event["token"]}\n\n...')
\end{lstlisting}

\begin{table*}[t]
\centering
\footnotesize
\renewcommand{\arraystretch}{1.3}
\begin{tabular}{@{}p{0.1cm}p{2.6cm}p{1.6cm}p{1.1cm}p{2.4cm}p{2.6cm}p{2.5cm}p{2.4cm}@{}}
\toprule
\textbf{\#} & \textbf{Application} & \textbf{TriggerHop} & \textbf{ServiceHop} & \textbf{SourceClass} & \textbf{SensitiveData} & \textbf{SourceIdentifier} & \textbf{ExpectedSink} \\
\midrule

\multicolumn{8}{@{}l}{\cellcolor{gray!10}\emph{A. Trigger hop coverage (one hop per trigger type)}} \\
\midrule

A1 & Weather Alert       & SQS          & ---       & \texttt{SsmParameter}    & Cloud API Key     & \texttt{api\_key}                 & Logging, Print \\
A2 & Document Processing & S3           & ---       & \texttt{GetSecretValue}  & DB Password       & \texttt{db\_password}             & ReturnValue \\
A3 & Payment Processing  & EventBridge  & ---       & \texttt{EnvVarSubscript}  & Payment Key       & \texttt{STRIPE\_KEY}      & Print \\
A4 & User Onboarding     & StepFunc.  & ---       & \texttt{SsmParameter}    & Crypto Key        & \texttt{encryption\_key}          & DynamoDBPutItem \\
A5 & Inventory Alert     & SNS          & ---       & \texttt{SsmParameter}    & Service Token     & \texttt{supplier\_token}     & Logging \\
A6 & User Profile Sync   & DynamoDBStr.& ---      & \texttt{EventSecret}     & Auth Secret       & \texttt{totp\_secret}             & RequestsCall \\
A7 & API Auth Forwarding & LambdaInv.  & ---      & \texttt{EventSecret}     & Bearer Token      & \texttt{Authorization}            & Logging \\

\midrule
\multicolumn{8}{@{}l}{\cellcolor{gray!10}\emph{B. Service-mediated hop coverage (no intervening trigger)}} \\
\midrule

B1 & Analytics Credentials & --- & S3       & \texttt{EnvVarSubscript}  & Payment Key       & \texttt{STRIPE\_API\_KEY}         & Logging \\
B2 & Webhook Secret Relay  & --- & SQS      & \texttt{GetSecretValue}  & Webhook Secret    & \texttt{webhook\_secret}          & ReturnValue \\
B3 & OAuth Token Store     & --- & DynamoDB & \texttt{EventSecret}     & OAuth Token       & \texttt{access\_token}            & Print \\
B4 & Config Exporter       & --- & SSM      & \texttt{EnvVarSubscript}  & Cloud Credential  & \texttt{AWS\_ACCESS\_KEY} & S3PutObject, Log \\
B5 & Order Signing & --- & DynamoDB & \texttt{SsmParameter} & Signing Key & \texttt{signing-key} & Print \\
B6 & Session Vault& --- & DynamoDB & \texttt{GetSecretValue} & Session Secret & \texttt{signing-secret} & Logging \\
B7 & Partner Token Store   & --- & SQL      & \texttt{GetSecretValue}  & API Key           & \texttt{api-key}                  & Print \\

\midrule
\multicolumn{8}{@{}l}{\cellcolor{gray!10}\emph{C. Multi-hop and mixed-service chains}} \\
\midrule

C1 & Medical Records      & SQS, S3           & ---         & \texttt{SsmParameter}    & Crypto Key        & \texttt{hipaa\_secret}   & DynamoDBPutItem \\
C2 & Credential Rotation  & EventBridge       & SSM         & \texttt{EnvVarSubscript}  & DB Password       & \texttt{DB\_PASSWORD}     & ReturnValue \\
C3 & IoT Telemetry        & SNS $\times$2     & ---         & \texttt{EventSecret}     & Device Credential & \texttt{device\_api\_key}         & Log, Print, HTTP \\
C4 & Order Pipeline       & S3, SNS, LambdaInv. & DynamoDB & \texttt{GetSecretValue}  & Payment Key       & \texttt{order\_secret}     & ReturnValue, Log, DynamoDBPutItem \\

\midrule
\multicolumn{8}{@{}l}{\cellcolor{gray!10}\emph{D--E. Sanitization barriers (D) and non-sensitive data (E); expected: no reported flow}} \\
\midrule

D1 & Encrypted Notification  & SQS        & ---       & \texttt{EnvVarSubscript}  & Service Key       & \texttt{SENDGRID\_API\_KEY}       & \textit{None (AES enc.)} \\
D2 & Password Hasher         & ---        & DynamoDB  & \texttt{EventSecret}     & User Password     & \texttt{password}                 & \textit{None (SHA-256)} \\
D3 & Signed Webhook          & SNS        & ---       & \texttt{GetSecretValue}  & HMAC Secret       & \texttt{hmac\_sign\_key}       & \textit{None (HMAC)} \\
D4 & KMS-Protected Export    & ---        & S3        & \texttt{SsmParameter}    & DB Credential     & \texttt{conn\_string}   & \textit{None (KMS enc.)} \\
E1 & Health Check Logger   & ---          & ---       & ---                       & Non-secret env var & \texttt{APP\_VERSION}            & \textit{(not sensitive)} \\
E2 & Metric Forwarder      & SNS          & ---       & ---                       & Non-secret event field & \texttt{event\_timestamp}    & \textit{(not sensitive)} \\

\midrule
\multicolumn{8}{@{}l}{\cellcolor{gray!10}\emph{F--I. Source and sink model coverage: diverse pairs (F), identity/PII (G), file credentials (H), outbound-email sink (I)}} \\
\midrule

F1 & Telegram Bot          & LambdaInv.  & ---      & \texttt{Hardcoded}       & Bot Token, API Key  & \texttt{BOT\_TOKEN}   & Print, HTTP \\
F2 & Slack Bot             & SQS          & ---       & \texttt{EnvVarSubscript}, \texttt{OsGetenv} & Platform Token & \texttt{SLACK\_API\_TOKEN}       & DynamoDBPutItem \\
F3 & Session Cache         & ---          & ---       & \texttt{EventSecret}     & Auth Credential   & \texttt{password}, \texttt{jwt\_token} & FileWrite, Print \\
F4 & E-Commerce Checkout   & S3           & ---       & \texttt{SsmParameter}, \texttt{EnvVarSubscript}, \texttt{EventSecret} & API Key, Card Token & \texttt{PAYMENT\_SECRET} & Print, Log, HTTP, S3PutObject, Return \\
G1 & Authenticated Profile & --- & --- & \texttt{CognitoPII}  & JWT Claims       & \texttt{claims[*]}                & Log, Print, Return \\
G2 & Cognito Post-Confirm   & --- & --- & \texttt{CognitoPII}  & User Attributes  & \texttt{userAttributes[*]}        & DynamoDBPutItem, Log \\
G3 & Medical Records PII    & S3  & --- & \texttt{EventSecret} & Patient PHI      & \texttt{SSN}, \texttt{date\_of\_birth} & S3PutObject, SNSPublish \\
H1 & Config Loader          & --- & --- & \texttt{FileSecret}  & File Credential  & \texttt{credentials.json}         & Log, Print, Return \\
I1 & Credential Mailer      & --- & --- & \texttt{GetSecretValue} & DB Password   & \texttt{db/credentials}           & SES SendEmail \\

\midrule
\multicolumn{8}{@{}l}{\cellcolor{gray!10}\emph{L. Current modeling limitations; known misses, counted against recall}} \\
\specialrule{0.1pt}{2pt}{2pt}
L1 & Clinical Triage & --- & --- & \textit{(unrecognized)} & Free-text PHI (SSN, Name) & \textit{(free text)} & Logging, Return \\
\specialrule{0.1pt}{2pt}{2pt}
L2 & Partner Reconciliation & --- & --- & \texttt{GetSecretValue}, \texttt{SsmParameter} & Partner API Key, Signing Secret & \texttt{partner\_api\_key}, \texttt{signing\_secret} & \textit{(unmodeled HTTP clients)} \\
\specialrule{0.1pt}{2pt}{2pt}
L3 & Tenant Provisioning Bridge & \textit{(Kafka)} & --- & \texttt{GetSecretValue}, \texttt{SsmParameter} & Provisioning Key, DB Password & \texttt{prov\_api\_key}, \texttt{tenant\_db\_password} & \textit{(unmodeled brokers)} \\

\bottomrule
\end{tabular}
\caption{\textsc{LeakBench} benchmark suite: 36 applications, ten categories in
four groups (A--C detection, D--E expected-negative controls, F--I source/sink
models, L limitations). Each ships equivalent Serverless Framework and AWS SAM
templates.}
\label{tab:benchmark-apps}
\end{table*}

\end{document}